\pdfoutput=1
\PassOptionsToPackage{hyphens,spaces,obeyspaces}{url}
\documentclass{iucr}
\usepackage{bm}
\usepackage{mathtools}
\usepackage{amssymb}
\usepackage{amsmath}
\usepackage{siunitx}
\usepackage{url}
\usepackage{color}
\usepackage{textgreek}
\usepackage[normalem]{ulem}
\usepackage{makecell}
\usepackage{cancel}
\usepackage{empheq}
\usepackage[dvipsnames]{xcolor}
\usepackage{enumitem}
\usepackage{etoolbox}
\makeatletter 
\renewcommand{\cite}[2][]{\@strip\@args{#2}\ifblank{#1}{\OLDcite\@args}{\OLDcite[#1]\@args}}
\makeatother
\robustify{\cite}   
\robustify{\citeasnoun}
\makeatletter
\newlength{\figwidth}\newlength{\figwidthwide}
\@ifclassloaded{iucr}%
  {\AtBeginDocument{\setlength{\figwidth}{\colwidth}\setlength{\figwidthwide}{\colwidth}}}%
  {\AtBeginDocument{\setlength{\figwidth}{0.55\textwidth}\setlength{\figwidthwide}{0.8\textwidth}}}
\@ifclassloaded{iucr}%
  {\newenvironment{widefigure}{\begin{figure*}[t]\begingroup\setlength{\colwidth}{\textwidth}\begin{figure}}%
                               {\end{figure}\endgroup\end{figure*}}}%
  {\newenvironment{widefigure}{\begin{figure}[t]}{\end{figure}}}
\makeatother

\newcommand{\chivals}[2]{$\chi_0=#1$, $\chi_h\chi_{\bar h}=#2$}

\newcommand{\Imag}{\operatorname{Im}}
\newcommand{\Real}{\operatorname{Re}}
\newcommand{\chb}{\chi_{\bar h}}
\newcommand{\Tin}{\Theta_\text{in}}
\newcommand{\Tout}{\Theta_\text{out}}
\newcommand{\SIsec}[1]{Section~S#1 of the supporting information}

\begin{document}

\title{A wave-optics model of bent Laue crystals for beamline simulations}

\author[a]{Manuel Sanchez del Rio\IUCrCemaillink{srio@esrf.eu}}
\author[a]{Jean-Pierre Guigay}
\affil[a]{European Synchrotron Radiation Facility, 71 Avenue des Martyrs, 38000 Grenoble, France}

\maketitle

\begin{synopsis}
	A model of flat and cylindrically bent Laue crystals for wave-optics beamline simulations, based on a semi-analytical crystal propagator, is implemented in the WOFRY package of OASYS. The model, validated against published calculations, is used to simulate diffraction profiles, and is applied to the design of a bent double-Laue monochromator.
\end{synopsis}

\begin{abstract}
A common choice for monochromatizing and focusing high-energy synchrotron beams is to use bent perfect crystals in Laue (transmission) geometry. 
They focus a monochromatic beam as a result of the dynamical diffraction inside the Borrmann fan, which produces in general two foci whose positions and intensities cannot be predicted by a geometrical model or simple lens equations.
We describe a model for Laue crystals and provide a computer implementation for the study of monochromators and focusing optics.
It uses a crystal propagator derived from the Takagi--Taupin equations for a constant strain gradient. The model covers flat and cylindrically bent crystals, elastically isotropic or anisotropic, in symmetric and asymmetric geometry, accepts an arbitrary incident wavefront, can be combined with any free-space propagator, and is implemented as an optical element of the WOFRY package of the OASYS suite. 
It reproduces published calculations of focal positions and propagated intensity maps.
We discuss the diffraction profiles of bent crystals (acceptance and exit profiles), and calculate them with the same propagator on an absolute scale. As an application, the asymmetry angle of the crystals of a bent double-Laue monochromator for the ESRF beamline ID11 is chosen.
\end{abstract}


\section{Introduction}
\label{sec:Intro}

Crystals used in transmission (Laue geometry) are common in beamlines working at high photon energies. At these energies the Bragg angles are small, so that a crystal used in reflection (Bragg geometry) would need a long footprint. In Laue geometry, instead, the beam crosses the crystal close to normal incidence. Laue monochromators, whether focusing, collimating or beam-expanding, are therefore found in many high-energy beamlines \cite{ID15, Martinson2014, Martinson2017, Rhoades2026}.
Bending the crystal brings two further advantages. First, it deforms the diffracting planes, which widens the angular acceptance and the energy bandwidth and thus increases the flux. Second, it allows the beam to be focused or collimated.
A crystal bent in the meridional direction focuses in the diffraction plane \cite{Suortti1988, SuorttiShulze}. Sagittal bending is useful for focusing the beams of wigglers and bending magnets, which have a large horizontal divergence. Sagittal focusing requires small bending radii (in the centimetre to metre range), and the elastically bent crystal then also shows an anticlastic curvature in the meridional direction \cite{Zhong2001, Shi2013, Yang2019, Dong2018}. 

The focusing by a bent Laue crystal, however, is not that of a lens. A ``crystal lens equation'' holds only in the limit of very thin crystals \cite{guigaySanchezdelrio2022}. In a crystal of finite thickness, the wave excited at a point of the entrance surface spreads over the whole Borrmann fan, so that the wavefront leaving the crystal is neither plane nor spherical. The dynamical theory of diffraction \cite{authierbook} accounts for this spreading and predicts focal conditions that have no geometrical counterpart and that exist even for a flat crystal \cite{Kohn2000}: in general, the diffracted beam has \emph{two} foci \cite{Nesterets2008, GuigayFerrero2013, GuigayFerrero2016}. This monochromatic, dynamical focusing coexists with two geometrical ones, namely the focusing of the rays coming from a polychromatic point source and the single-ray polychromatic focusing \cite{Schulze1998, PengQi, PengQi2021}. Predicting accurately where a bent Laue crystal focuses, and with which size and intensity, therefore requires a wave-optical treatment.

Such a treatment is not usually available in beamline simulation codes, although wave optics has become central to beamline design. The X-ray beams of new or upgraded storage rings have a large coherent fraction, and their simulation increasingly relies on wavefront propagation \cite{hyerarchical}, often complemented by hybrid methods that combine ray tracing and wave optics \cite{hybrid}, by Monte Carlo sampling of the radiation emitted by many electrons \cite{Chubar2011b}, or by coherent-mode decomposition \cite{glassEPL}. Among the wave-optics codes, SRW \cite{codeSRW} includes perfect flat crystals in Bragg geometry \cite{codeSRWcrystals}: the incident field is decomposed into plane waves by a Fourier transform, each component is multiplied by the plane-wave diffraction amplitude \cite{ZachariasenBook}, and the result is transformed back. This procedure relies on the translation invariance of a flat crystal and therefore cannot be extended to a bent one.

For bent crystals one must instead solve the Takagi--Taupin equations \cite{Takagi1962, Takagi, Taupin, Taupin1967}. Their numerical integration by finite differences is a standard technique in X-ray topography \cite{Authier1968, Epelboin1983, Gronkowski1991}, and it has also been applied to the focusing of the diffracted beam \cite{Nesterets2008}. A finite-element solution has been developed as well \cite{Honkanen2018}. These calculations, however, are usually too costly to be included in the simulation of a complete beamline with its many components.

In this work we take a different route. For a crystal deformed with a constant strain gradient the Takagi--Taupin equations have a closed-form solution for a point source on the entrance surface \cite{Katagawa1974, Chukhovski1977}, which was later written in a form suited to focusing calculations by \citeasnoun{GuigayFerrero2013} and \citeasnoun{GuigayFerrero2016}. This solution is the propagator of the crystal: integrating it with the incident field gives the diffracted field on the exit surface. The crystal then behaves like any other optical element of a wave-optics code, at the cost of a single numerical integral, so that a focal scan or an intensity map takes only seconds on a laptop.

The paper makes four contributions.
\begin{enumerate}[leftmargin=*, itemsep=1pt, topsep=2pt]
	\item We summarize the theory needed to compute the crystal propagator and the diffracted field, based on \citeasnoun{GuigayFerrero2013} and \citeasnoun{GuigayFerrero2016}, and extend it to elastically anisotropic plates and to plates bent to two radii (Section~\ref{sec:theory}).
\item We implement a ``Laue crystal'' element in the wave-optics package WOFRY \cite{WOFRYoptics} of the OASYS suite \cite{codeOASYS}. It covers flat and cylindrically bent crystals, elastically isotropic or anisotropic, in symmetric and asymmetric geometry and accepts any incident one-dimensional wavefront (Section~\ref{sec:implementation}).
\item We validate it against published calculations (Section~\ref{sec:results}). In doing so, we found that some figures of \citeasnoun{GuigayFerrero2013}, and those of \citeasnoun{GuigayFerrero2016} at \SI{20}{\kilo\eV}, must be revised, because the susceptibilities used there mix two time conventions. We give a consistent rule and correct the affected results (\SIsec{3}). We also found two published focal widths that we believe to be in error (\SIsec{4}).
\item We show how the diffraction profiles of bent crystals (acceptance and exit profiles, and integrated reflectivity) are obtained from the propagator, and we apply this procedure to the choice of the asymmetry angle of a bent double-Laue monochromator and to the integrated reflectivity of its pair of crystals, checked by a direct propagation through both (Sections~\ref{sec:diffractionprofiles} and~\ref{sec:LLoptimization}).
\end{enumerate}

\vspace{2mm}
Before presenting the crystal model, we recall how WOFRY treats optical elements. It describes the radiation by a coherent wavefront sampled on a regular grid; here we use one-dimensional wavefronts, which represent a field invariant along the second transverse direction.
Free-space transport is performed either by direct summation of the Rayleigh--Sommerfeld integral \cite{goodmanfourier} or by a Fresnel propagator evaluated with fast Fourier transforms, in a ``zoom'' variant that rescales the arrival window \cite{WOFRYoptics}. Some optical elements are \emph{thin}, i.e.\ they can be described by a complex transmission factor that multiplies the incident field. Others are not: for these, one defines an entrance and an exit plane, perpendicular to the incoming and outgoing beams respectively, and the element supplies the transformation of the field between the two planes, as is done for grazing-incidence mirrors \cite{SanchezdelRio2020}. The Laue crystal presented here belongs to this second kind.

\section{The crystal propagator $G$}
\label{sec:theory}

This section collects the results of the dynamical theory that are implemented in the code. They are taken from \citeasnoun{GuigayFerrero2013} for the symmetric and from \citeasnoun{GuigayFerrero2016} for the asymmetric Laue case [see also \citeasnoun{guigaySanchezdelrio2022}], and are arranged from the most general expression to its particular cases; Section~\ref{sec:anisotropy} extends them to anisotropic crystals and to plates bent to two radii. The symbols are gathered in Table~\ref{tab:symbols}.

\subsection{Definition and general expression}
\label{sec:TT}

\begin{figure}[ht]
\centering
\includegraphics[width=0.95\figwidth]{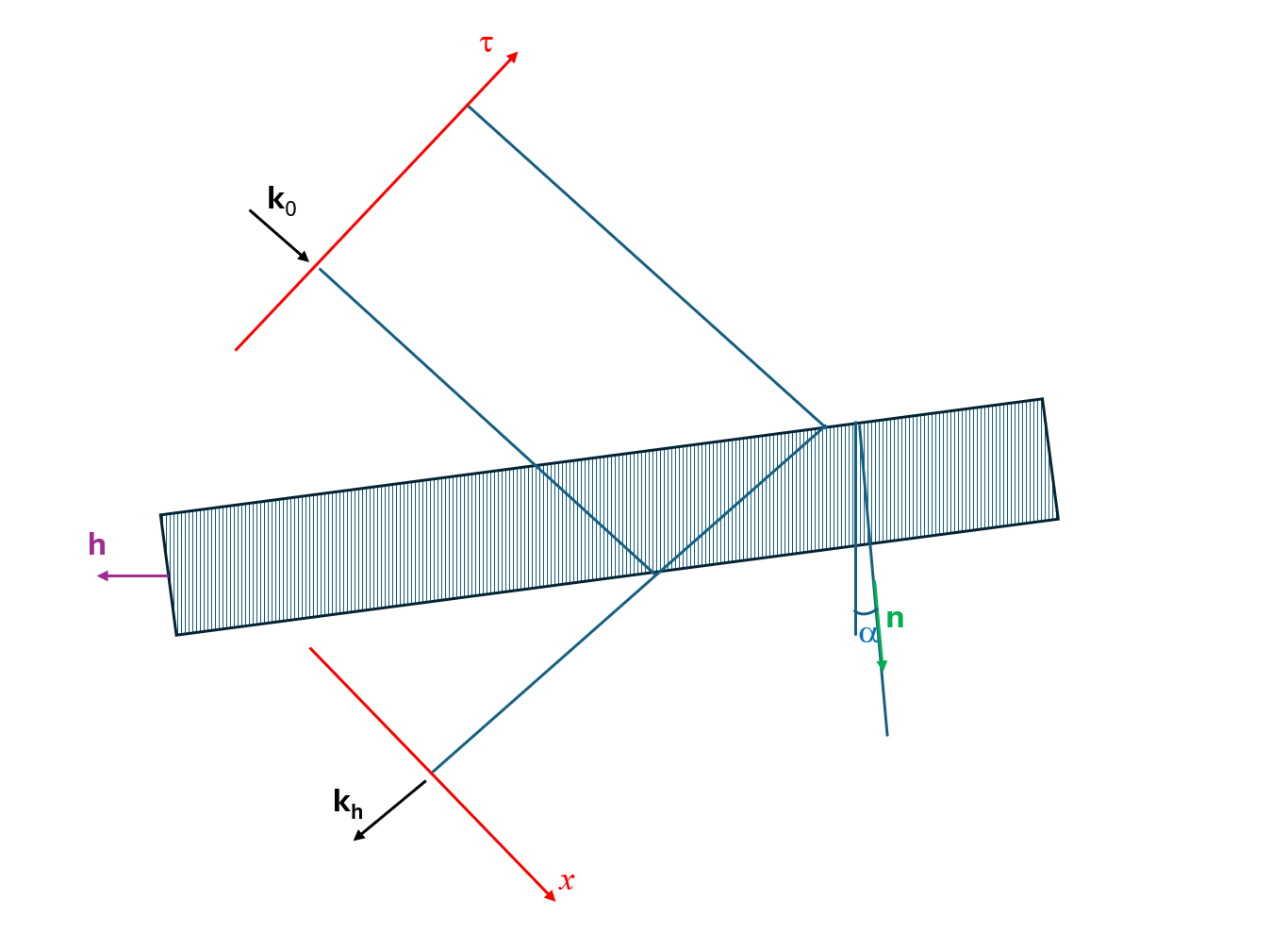}
	\caption{Laue diffraction geometry. A crystal slab of normal $\mathbf{n}$ and reciprocal-lattice vector $\mathbf{h}$ diffracts an incident beam of wavevector $\mathbf{k}_0$ into a beam of wavevector $\mathbf{k}_h$; $\alpha$ is the asymmetry angle between the diffracting planes and the surface normal; $\theta_1$ and $\theta_2$ are the angles of $\mathbf{k}_0$ and $\mathbf{k}_h$ with the surface normal. $\tau$ and $x$ are the transverse coordinates on the entrance and exit planes. The origin $O$ of $\tau$ is on the incident ray that enters the crystal at the centre of the entrance surface. The origin $O'$ of $x$ is at the centre of the Borrmann fan of this point, which reaches the exit plane between $x=-a$ and $x=a$. The dotted lines are an incident ray from a point $\tau$ and a reflected ray to a point $x$; they intersect at the point of oblique coordinates $(s_o,s_h)$, measured along $\mathbf{k}_0$ and $\mathbf{k}_h$.}
\label{fig:sketch}
\end{figure}

A monochromatic incident beam of mean wavevector $\mathbf{k}_0$ is Bragg-reflected by the planes of reciprocal-lattice vector $\mathbf{h}$ into a beam of mean wavevector $\mathbf{k}_h = \mathbf{k}_0 + \mathbf{h}$. The incident amplitude $D_\text{inc}(\tau)$ is given on the \emph{entrance plane}, normal to $\mathbf{k}_0$, as a function of the transverse coordinate $\tau$; the reflected amplitude $D_h(x)$ is sought on the \emph{exit plane}, normal to $\mathbf{k}_h$, as a function of the transverse coordinate $x$ (Fig.~\ref{fig:sketch}).

For a coherent incident beam the two amplitudes are related by
\begin{equation}
D_{h}(x)=
\int_{-\infty}^{\infty}\! \mathrm{d}\tau\,
D_\text{inc}(\tau)\;
G\!\bigl(x,\tau\bigr),
\label{eq:propagator_integral}
\end{equation}
where the crystal propagator $G(x,\tau)$ is the field produced on the exit plane by a point source at $\tau$ on the entrance plane (the ``influence function'' of the Takagi--Taupin equations). Everything the crystal does to the wavefront is contained in $G$.

The propagator is naturally written in the oblique coordinates $(s_o,s_h)$ measured along the incident and reflected directions. It differs from zero only inside the Borrmann fan of the source point, which illuminates a segment of width $2a=t_1\sin2\theta_B$ of the exit plane, so that the integration limits in equation~(\ref{eq:propagator_integral}) are finite. With the definitions of Table~\ref{tab:symbols}, the oblique coordinates of an exit point relative to the source point are $s'_o=(a+x-\tau/\gamma)/\sin 2\theta_B$ and $s'_h=\gamma(a-x+\tau/\gamma)/\sin 2\theta_B$ \cite[\S5]{GuigayFerrero2016}, hence $s'_o s'_h = \gamma [a^2-(x-\tau/\gamma)^2]/\sin^2 2\theta_B$, the combination that appears below.

\begin{table}[ht]
\centering
\caption{Symbols used in Section~\ref{sec:theory}. $\theta_B$ is taken positive; $\alpha$, $\theta_1$, $\theta_2$ and $R$ may have either sign ($R>0$ when the source faces the convex side). The polarization factor $C$ ($1$ for $\sigma$, $\cos2\theta_B$ for $\pi$ polarization) is omitted throughout and is restored by replacing $\chi_{h}$ with $C\chi_{h}$. The strain term of the table is $g=-\sin\alpha\,[\gamma+(1+\rho_\nu)\cos^2\theta_1]/(\sin2\theta_B\cos\theta_B)$.}
\label{tab:symbols}
\begin{tabular*}{\linewidth}{@{}l@{\extracolsep{\fill}}>{\raggedright\arraybackslash}p{0.56\linewidth}@{}}
\toprule
Symbol & Meaning \\
\midrule
$k=2\pi/\lambda$ & vacuum wavenumber \\
$\theta_B$, $\alpha$ & Bragg angle, asymmetry angle ($\alpha=0$: symmetric) \\
$t$, $R$ & crystal thickness, bending radius (tangential) \\
$\theta_{1,2}=\alpha\pm\theta_B$ & directions of incident and reflected rays \\
$t_{1,2}=t/\cos\theta_{1,2}$ & paths of incident and reflected rays \\
$\gamma=\cos\theta_1/\cos\theta_2$ & asymmetry ratio, $=t_2/t_1$ \\
$a=(t_1/2)\sin2\theta_B$ & half-width of the Borrmann fan \\
$\chi_0$, $\chi_h$, $\chb$ & Fourier components of the susceptibility \\
$\Omega=(k^2/4)\,\chi_h\chb$ & Bragg coupling \\
$Z=2\sqrt{\Omega\gamma}/\sin2\theta_B$ & scale of the flat-crystal propagator \\
$A$ & strain-gradient parameter, equation~(\ref{eq:Avalue}) \\
$\omega=\chi_0(1-\gamma)/(2\sin2\theta_B)$ & refraction term of the asymmetric cut \\
$\rho_\nu$ & elastic factor, factor of $z^2$ in $u_z$ (Section~\ref{sec:cylindrical}) \\
$\rho_\text{eff}$ & effective elastic factor, equations~(\ref{eq:rhoeff})--(\ref{eq:rhoeffgen}) \\
$g=A \gamma R / (k \sin^2 2\theta_B)$ & strain term, independent of $R$ \\
$K_1=\exp[ik\chi_0(t_1+t_2)/4]$ & mean refraction, normal absorption \\
$K_2=ik\chi_h/2$ & Takagi--Taupin coupling constant \\
$K_3=1/\sin2\theta_B$ & Jacobian, $|ds_h|=K_3\,d\tau$ \\
$K=K_1K_2K_3$ & constant factor of the propagator \\
$p$, $q$ & source-to-crystal and crystal-to-observer distances \\
\bottomrule
\end{tabular*}
\end{table}

The deformation enters the Takagi--Taupin equations through the phase factor $\exp(\mp i \mathbf{h}\cdot\mathbf{u})$, multiplying the Fourier components $\chi_h$ and $\chi_{\bar{h}}$, respectively, where $\mathbf{h}$ is the diffraction vector of the non-deformed crystal, and $\mathbf{u}(s_o,s_h)$ is the displacement field. We consider deformations with a constant strain gradient \cite{authierbook}, for which \cite[equation~3]{GuigayFerrero2016} and \cite[equation~8]{guigaySanchezdelrio2022}
\begin{equation}\label{eq:hu}
\mathbf{h}\cdot\mathbf{u}(s_o,s_h) = -A\,s_o s_h + \varphi_1(s_o) - \varphi_2(s_h),
\end{equation}
with $A=-\partial^2(\mathbf{h}\cdot\mathbf{u})/\partial s_o \partial s_h$ constant, $(s_o,s_h)$ being measured from the point $\tau=0$ of the entrance surface. The propagator is then \cite[equations~14a and~29]{GuigayFerrero2016} and \cite[equation~11 and Appendix~B]{guigaySanchezdelrio2022}
\begin{equation}\label{eq:propagator_general}
G(x,\tau) =
\begin{cases}
\begin{aligned}
	&M\!\left( i \frac{\Omega}{A}, 1, i A \gamma \frac{a^2 - (x-\tau/\gamma)^2}{\sin^2 2\theta_B}\right) \\
&\quad{}\times K\, e^{i k\, S_P(x,\tau)}
\end{aligned}, & \left|x-\dfrac{\tau}{\gamma}\right| \le a; \\[8pt]
0, & \text{otherwise},
\end{cases}
\end{equation}
where $M$ is the Kummer confluent hypergeometric function and \cite[equation~11]{guigaySanchezdelrio2022}
\begin{equation}\label{eq:SP}
S_P(x,\tau) = \left(x-\frac{\tau}{\gamma}\right) \omega - \frac{1}{k}\,\mathbf{h}\cdot\mathbf{u}(x,\tau),
\end{equation}
where $\mathbf{h}\cdot\mathbf{u}(x,\tau)$ is the value of $\mathbf{h}\cdot\mathbf{u}$ at the intersection of the incident ray at point $\tau$ with the reflected ray that reaches the exit point $x$, of oblique coordinates $s_o=(a+x)/\sin2\theta_B$ and $s_h=-\tau/\sin2\theta_B$.

Three physical ingredients can be read in these expressions:
\begin{itemize}
	\item The constant factor $K_1=\exp[ik\chi_0(t_1+t_2)/4]$ carries the mean refraction and the normal absorption of a plate of uniform thickness; $K_2=ik\chi_h/2$ is the coupling constant of the Takagi--Taupin equations, and $K_3=1/\sin2\theta_B$ the Jacobian of the change from the oblique coordinate $s_h$ to $\tau$ in equation~(\ref{eq:propagator_integral}); their product is $K=K_1K_2K_3$.
	\item The Kummer function, which depends on the Bragg coupling $\Omega$ and on the strain gradient $A$, describes the multiple Bragg scattering (the dynamical part).
	\item The phase factor $e^{ikS_P(x,\tau)}$ is the single-scattering (kinematical) term: $G$ reduces to $K\,e^{ikS_P}$ when $M\simeq1$, i.e.\ for $|\Omega| t_1 t_2\ll1$ and $|A| t_1 t_2\ll1$ (thin crystals; see the kinematical limit in Section~\ref{sec:pointsource}).
\end{itemize}
This paper, like \citeasnoun{GuigayFerrero2013} and \citeasnoun{GuigayFerrero2016}, writes a plane wave as $\exp[i(\mathbf{k}\cdot\mathbf{r}-\omega_\gamma t)]$, with $\omega_\gamma$ the angular frequency (the subscript distinguishes it from the refraction term $\omega$). With this convention the normal-absorption factor $K_1$ decays for $\Imag\chi_0>0$; the opposite convention, $\exp[-i(\mathbf{k}\cdot\mathbf{r}-\omega_\gamma t)]$, requires $\Imag\chi_0<0$. The three Fourier components of the susceptibility, $\chi_0$, $\chi_h$ and $\chb$, must be expressed in this convention. This choice affects the intensities of the foci (Section~\ref{sec:results} and \SIsec{3}).

\subsection{Strain gradient of a cylindrically bent isotropic plate}\label{sec:cylindrical}

For cylindrical bending of an elastically isotropic plate the displacement $\mathbf{u}(\mathbf{r})$ depends only on the coordinates, the radius $R$, the thickness $t$ and the Poisson ratio \cite[equation~16]{GuigayFerrero2016}, following \citeasnoun{Nesterets2008}; this field and the derivation of $A$ are recalled in \SIsec{5}. It gives $\mathbf{h}\cdot\mathbf{u}$ in the form of equation~(\ref{eq:hu}) apart from a constant, $k\rho_\nu t^2\sin\alpha\sin\theta_B/(4R)$, which comes from the term in $\rho_\nu z^2$ of the displacement (\SIsec{5.1}). This constant only adds a uniform phase to $G$; as in \cite[\S3]{GuigayFerrero2016}, it is omitted from $S_P$ [equation~(\ref{eq:SPcyl})] and from all the expressions that follow, and it does not affect any intensity. The other terms give \cite[equation~17]{GuigayFerrero2016} and \cite[equation~53]{guigaySanchezdelrio2022}
\begin{equation}\label{eq:Avalue}
	A=-\frac{h \sin\alpha}{R} \left[ 1 +
	\frac{1+\rho_\nu}{2}
	(\cos 2\alpha + \cos 2 \theta_B) \right],
\end{equation}
with $h=|\mathbf{h}|=2k\sin\theta_B$, and \cite[equation~18]{GuigayFerrero2016} and \cite[equation~54]{guigaySanchezdelrio2022}
\begin{equation}
\varphi_{1,2}(s)=\pm\frac{k}{2R}\left[\mu_{1,2}(s\sin2\theta_B)^2 - a_{1,2}\,s\sin2\theta_B\right], \nonumber
\end{equation}
where \cite[equation~20]{GuigayFerrero2016} and [ibid., equation~(19)]
\begin{equation}
a_{1,2}=(t/\cos\theta_B)(\cos\alpha\sin\theta_{1,2}+\rho_\nu\sin\alpha\cos\theta_{1,2}) \nonumber
\end{equation}
and 
\begin{align}
    \mu_{1}&=\frac
{\sin\alpha (\sin^2\theta_{1} + \rho_\nu \cos^2\theta_{1})+\cos\alpha \sin 2\theta_{1}}
{\sin 2 \theta_B \cos \theta_B}=\frac{1}{\cos\theta_2}-g, \nonumber\\
    \mu_{2}&=\frac
{\sin\alpha (\sin^2\theta_{2} + \rho_\nu \cos^2\theta_{2})+\cos\alpha \sin 2\theta_{2}}
{\sin 2 \theta_B \cos \theta_B}=-\frac{1}{\cos\theta_1}-\frac{g}{\gamma^2}, \nonumber
\end{align}
with $g$ given in Table~\ref{tab:symbols}: the dependence of $\mu_{1,2}$ on the elastic factor is contained in $g$ (the second forms are exact for any $\alpha$, $\theta_B$ and $\rho_\nu$).
Inserted in equation~(\ref{eq:SP}), they give
\begin{multline}\label{eq:SPcyl}
	S_P(x,\tau) = \left(x-\frac{\tau}{\gamma}\right) \omega -
	\frac{\mu_1 (a+x)^2 -a_1 (a+x) }{2 R} \\
    {}-\frac{\mu_2 \tau^2 + a_2 \tau}{2 R} -
    \frac{g}{\gamma R}(a + x)\,\tau ,
\end{multline}
with $g$ given in Table~\ref{tab:symbols}. In \S4 of \citeasnoun{GuigayFerrero2016} the second term is written as $-(\mu_1 x^2 + x t_1\sin\theta_1)/2R$, which differs from equation~(\ref{eq:SPcyl}) by the constant phase $\phi_c=(\mu_1 a^2 - a a_1)/2R$ (using $2\mu_1 a - a_1 = t_1\sin\theta_1$); $\phi_c$ vanishes for $\alpha=0$ and does not affect the intensities. Unlike the constant of $\mathbf{h}\cdot\mathbf{u}$ above, $\phi_c$ is kept: the code uses equation~(\ref{eq:SPcyl}) as written.

Equation~(\ref{eq:Avalue}) has two properties: (i) $A$ is proportional to $1/R$, so that for a flat crystal it vanishes together with the deformation terms of $S_P$, which reduces to the refraction term $(x-\tau/\gamma)\,\omega$; (ii) $A$ is proportional to $\sin\alpha$, so that it vanishes for a symmetric crystal at any radius, but the bending does not disappear from the problem: it acts only through the phase $S_P$.

The elastic properties enter through the single factor $\rho_\nu$, the factor of $z^2$ in the displacement normal to the plate \cite[equation~16]{Nesterets2008}. For an isotropic plate of Poisson ratio\footnote{In terms of the elastic compliances, $\nu=-s_{13}/s_{11}$, with 1 the bending direction along the surface and 3 the normal to the plate; for an isotropic material $s_{13}=s_{12}$. For an anisotropic crystal this ratio depends on the orientation of the plate (Section~\ref{sec:anisotropy}).} $\nu$, two cases are usually distinguished, both particular cases of a third, more general one:
\begin{enumerate}
\item A single moment bends the plate to a radius $R$, and the plate is free to bend anticlastically in the transverse direction. This is \emph{plane stress}, and $\rho_\nu=\nu$.
\item A second, transverse moment cancels the anticlastic curvature, so that the plate takes a pure cylindrical shape \cite[Appendix~B]{codeCRYSTAL}. This is \emph{plane strain}, and $\rho_\nu=\nu/(1-\nu)$.
\item In general, two moments give independent radii, $R$ (tangential) and $R_s$ (sagittal), and $\rho_\nu=\nu(1+R/R_s)/(1-\nu)$, which includes plane stress ($R_s=-R/\nu$) and plane strain ($R_s=\infty$) [\SIsec{5.3}].
\end{enumerate}
Unless stated otherwise, all the calculations of this paper use $\rho_\nu=0.22$ for silicon, the value of \citeasnoun{Nesterets2008}, also used by \citeasnoun{Wang2024} and \citeasnoun{Wang2026}. For diamond $\rho_\nu=0.05$. These values agree with the plane-strain values of the anisotropic plate for the symmetric 111 Laue reflection (in-plane axis along [111], normal along $[\bar{1}10]$; this is the cut of Tables~S8 and~S9 of the supporting information, the cut of Section~\ref{sec:LLoptimization} being discussed in \SIsec{5.4}), 0.23 for silicon and 0.049 for diamond, computed with the code of \citeasnoun{Zhang2014} (script \texttt{elastic\_rho.py} of the data repository).

For asymmetric cuts the anisotropy matters more: the bending direction is no longer along [111], the compliances in the frame of the plate change, and for this cut the plane-strain $\rho_\nu$ of silicon increases from 0.23 at $\alpha=0$ to 0.29 at $|\alpha|=20^\circ$ and 0.35 at $40^\circ$; in addition, a shear term appears in the displacement field. Both effects are included in Section~\ref{sec:anisotropy}.

\subsection{Strain gradient including crystal anisotropy}\label{sec:anisotropy}

The elastic properties enter equations~(\ref{eq:Avalue}) and~(\ref{eq:SPcyl}) only through the factor of $z^2$ in $\mathbf{h}\cdot\mathbf{u}$. For any plate bent to the radius $R$ in the diffraction plane,
$\mathbf{h}\cdot\mathbf{u}=(h\cos\alpha/R)\,xz+(h\sin\alpha/2R)\,(x^2+\rho_\text{eff}\,z^2)$, which defines the effective elastic factor
\begin{equation*}
\rho_\text{eff}=\frac{R}{h\sin\alpha}\,\frac{\partial^2(\mathbf{h}\cdot\mathbf{u})}{\partial z^2}.
\end{equation*}
All the results of Section~\ref{sec:cylindrical} hold with $\rho_\nu$ replaced by $\rho_\text{eff}$; for an isotropic plate $\rho_\text{eff}=\rho_\nu$. The code takes $\rho_\nu$ as an input, so $\rho_\text{eff}$ can be entered directly. Its value depends on how the plate is bent; the derivations are given in \SIsec{5.2} and \SIsec{5.3}.

For an anisotropic plate bent by a single moment (plane stress),
\begin{equation}\label{eq:rhoeff}
\rho_\text{eff}=-\frac{s_{13}-s_{15}\cot\alpha}{s_{11}},
\end{equation}
with the compliances $s_{ij}$ of the crystal expressed in the frame of the plate (Voigt notation: 1, 2, 3 for $x$, $y$, $z$, with $y$ perpendicular to the diffraction plane, and 5 for the shear $xz$). The first term is the factor of $z^2$ in $u_z$; the second comes from the shear strain, which adds a term in $z^2$ to $u_x$ \cite[Appendix~B]{codeCRYSTAL}. This is the elastic factor of the anisotropic strain gradient of \citeasnoun{SchulzeChapman1995}, who considered a plate bent by a single moment.

For a plate bent by two moments to a tangential radius $R$ and a sagittal radius $R_s$,
\begin{multline}\label{eq:rhoeffgen}
\rho_\text{eff}=-\bigl[(s_{13}-s_{15}\cot\alpha)(s_{22}-\kappa s_{12}) \\
{}+(s_{23}-s_{25}\cot\alpha)(\kappa s_{11}-s_{12})\bigr]/D,
\end{multline}
with $\kappa=R/R_s$ and $D=s_{11}s_{22}-s_{12}^2$. For $\kappa=s_{12}/s_{11}$, the anticlastic curvature of a plate bent by a single moment, the second term vanishes and equation~(\ref{eq:rhoeffgen}) reduces to equation~(\ref{eq:rhoeff}) (plane stress); for $\kappa=0$ (plane strain) it gives equation~(\ref{eq:rhoeff}) with the reduced compliances $s_{ij}-s_{i2}s_{2j}/s_{22}$; and for an isotropic plate $\rho_\text{eff}=\nu(1+\kappa)/(1-\nu)$. In all these cases $R$ is the tangential radius; the sagittal radius enters only through $\kappa$.

The compliances $s_{16}$ and $s_{26}$, which couple the bending to a twist, do not enter $\rho_\text{eff}$. A twisted plate, however, tilts the diffracting planes by an angle proportional to the height in the beam, which a one-dimensional model cannot describe; the crystal cut is therefore chosen free from twist (Section~\ref{sec:LLoptimization} and \SIsec{5.4}).

For the 111 reflection $s_{15}$ vanishes at $\alpha=0$, so that $s_{15}\cot\alpha$ tends to a finite value, and the shear term does not vanish for small asymmetries. For silicon, $\rho_\text{eff}\to1.07$ (plane stress) for $\alpha\to0$, for any cut; at finite $\alpha$ it depends on the cut (Table~S8 and \SIsec{5.4}). This is 5--6 times the isotropic values, $\rho_\nu=0.18$ (plane stress) or 0.22 (close to plane strain). With the latter, used in the comparisons with published calculations of Section~\ref{sec:results}, the strain gradient $A$ is about 40\% larger with $\rho_\text{eff}$ than with this value; the anisotropic values must therefore be used to design a crystal, as done in Section~\ref{sec:LLoptimization}.

\subsection{Flat and symmetric limits}\label{sec:limits}

When $A\to0$ the first argument of the Kummer function diverges and the function becomes a Bessel function, $M(i\Omega/A,1,iAy)\to J_0(2\sqrt{\Omega y})$; with the third argument of equation~(\ref{eq:propagator_general}) this is $J_0\bigl(Z\sqrt{a^2-(x-\tau/\gamma)^2}\bigr)$, with $Z$ of Table~\ref{tab:symbols}. This is seen in the series of the auxiliary function $G_h$ of \citeasnoun{GuigayFerrero2016} [their equation~(9)], whose terms obey $a_n = -(\Omega + i A n)\,a_{n-1}/n^2$: for $A=0$ they reduce to $a_n = -\Omega\,a_{n-1}/n^2$, the terms of the series of $J_0$ [their equation~(13a)].

For a \emph{flat} crystal ($R\to\infty$), equation~(\ref{eq:propagator_general}) becomes, for any asymmetry [see also \citeasnoun{kato1961} and \citeasnoun{Guigay1999}],
\begin{equation}\label{eq:prop_flat}
G(x,\tau) =
\begin{cases}
\begin{aligned}
&J_0\!\left(Z\sqrt{a^2-(x-\tau/\gamma)^2}\right) \\
&\quad{}\times K\, e^{ik\omega (x-\tau/\gamma)}
\end{aligned}, & \left|x-\dfrac{\tau}{\gamma}\right| \le a; \\[8pt]
0, & \text{otherwise}.
\end{cases}
\end{equation}
This propagator depends on $x$ and $\tau$ only through $x-\tau/\gamma$. A flat crystal is translation invariant: equation~(\ref{eq:propagator_integral}) is a convolution in the variable $\tau/\gamma$ (a plain convolution for $\gamma=1$). A bent crystal is not, because $S_P$ does not depend on $x$ and $\tau$ through $x-\tau/\gamma$ alone \cite{GuigayFerrero2013}; this is why the Fourier-space method used for flat crystals (Section~\ref{sec:Intro}) does not extend to bent ones.

For a \emph{bent symmetric} crystal ($\alpha=0$, hence $A=0$, $\gamma=1$, $\omega=0$, $g=0$, $\mu_{1,2}=\pm1/\cos\theta_B$) the Kummer function is again a Bessel function, but the deformation phase $\mathbf{h}\cdot\mathbf{u}$ of $S_P$ remains. Since the elastic factor appears only through $\rho_\text{eff}\sin\alpha$, which vanishes at $\alpha=0$ for an isotropic plate and, for an anisotropic one, when $s_{15}$ vanishes at $\alpha=0$, as for the 111 reflection (Section~\ref{sec:anisotropy}), the propagator of a bent symmetric crystal does not depend on the elastic constants.

In practice, the code evaluates $J_0$ directly for $\alpha=0$, flat or bent, where $A=0$ exactly and the Kummer form cannot be evaluated. A flat asymmetric crystal is computed with the Kummer form at a very large radius ($R>\SI{1}{\kilo\meter}$).

\section{The diffracted field $D_h$}
\label{sec:Dh}

The propagator gives the field diffracted by the crystal for any incident field, through equation~(\ref{eq:propagator_integral}). This section gives the expressions of $D_h$ that the code evaluates, for incident fields of increasing generality. For a point source on the entrance surface $D_h$ is the propagator itself, and its closed form shows where the two foci come from (Section~\ref{sec:pointsource}). For an arbitrary incident wavefront $D_h$ is one integral over the Borrmann fan, the expression that makes the crystal a general optical element (Section~\ref{sec:anytopoint}). For a point source at a finite distance, the field on the exit surface and at any distance downstream of the crystal is again a single integral, which is the form used to locate the foci (Section~\ref{sec:distantp}).

\subsection{Point source on the entrance surface}\label{sec:pointsource}

For a point source at the origin of the entrance surface, $D_\text{inc}(\tau)=\delta(\tau)$, equation~(\ref{eq:propagator_integral}) gives $D_h(x)=G(x,0)$: the exit field is the propagator itself, confined to $|x|\le a$.

The four cases of interest (from the most general to the most particular: bent asymmetric, bent symmetric, flat asymmetric and flat symmetric) follow from equations~(\ref{eq:propagator_general}) and~(\ref{eq:prop_flat}); all the expressions below hold for $|x|\le a$, and $D_h(x)=0$ for $|x|>a$.

\emph{(1) Bent asymmetric} crystal \cite[equation~23]{GuigayFerrero2016}:
\begin{multline}\label{eq:propagator_bent}
D_h(x) =
	M\!\left( i \frac{\Omega}{A}, 1, i A \gamma \frac{a^2 - x^2}{\sin^2 2\theta_B}
\right) \\
{}\times K\,\exp\!\Bigl[i k
\Bigl(\omega x -
\frac{\mu_1 (a+x)^2 - a_1 (a+x)}{2 R}
\Bigr)\Bigr].
\end{multline}

\emph{(2) Bent symmetric} crystal \cite[equation~10]{GuigayFerrero2013} and \cite[equation~26]{GuigayFerrero2016} 
($\alpha=0$, therefore $\gamma=1$, $\theta_{1,2}=\pm\theta_B$, $t_1=t_2=t/\cos\theta_B$, $a=t\sin\theta_B$, $A=\omega=g=0$, $\mu_{1,2}=\pm1/\cos\theta_B$ and $a_{1,2}=\pm t\tan\theta_B$):
\begin{equation}\label{eq:Dx0symmetrical}
D_h(x) =
J_{0}\!\left(Z\sqrt{a^2-x^2}\right)\,K\,
\exp\!\Bigl[-i k\,\frac{x(x+a)}{2 R \cos\theta_B}\Bigr].
\end{equation}
The two phase factors have a simple optical meaning \cite{GuigayFerrero2013}: the linear one is a uniform deviation $a/(2R\cos\theta_B)$ of the reflected beam, and the quadratic one is the transmission function of a cylindrical lens of focal distance $R\cos\theta_B$.

\emph{(3) Flat asymmetric} crystal:
\begin{equation}\label{eq:prop_flat_asymmetric}
D_h(x) =
J_{0}\!\left(Z\sqrt{a^2-x^2}\right) K\, e^{i k \omega x},
\end{equation}
where the linear phase is the refraction of the asymmetric cut, which tilts the reflected wavefront.

\begin{figure}[ht]
\centering
\includegraphics[width=\figwidth]{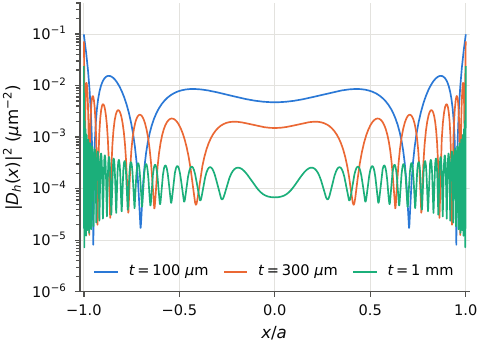}
\caption{Intensity $|D_h(x)|^2$ on the exit surface of a flat symmetric Si~111 crystal at \SI{17}{\kilo\eV} for a point source on the entrance surface, equation~(\ref{eq:prop_symmetric}), for thicknesses $t=100$, 300 and \SI{1000}{\micro\meter}. The abscissa is scaled by the half-width of the Borrmann fan, $a=11.6$, $34.9$ and \SI{116.3}{\micro\meter}. Susceptibilities: \chivals{(-3.3571+0.0182\,i)\times10^{-6}}{(3.2041-0.0460\,i)\times10^{-12}}.}
\label{fig:fig_Du_si111_17}
\end{figure}

\emph{(4) Flat symmetric} crystal, the classical result of \citeasnoun{kato1961} [see also \citeasnoun{Guigay1999}]:
\begin{equation}\label{eq:prop_symmetric}
D_h(x) =
J_{0}\!\left(Z\sqrt{a^2-x^2}\right) K,
\end{equation}
where, for $\gamma=1$, $Z=k\sqrt{\chi_h\chb}/\sin2\theta_B$. The modulus $|D_h|$ equals $|K|$ at the edges of the fan, $x=\pm a$, and oscillates inside it with a number of fringes that grows with the thickness (Fig.~\ref{fig:fig_Du_si111_17}).

\emph{Kinematical limit.} For a crystal much thinner than the Pendell\"osung period $\Lambda_L=\lambda(\cos\theta_1\cos\theta_2)^{1/2}/\allowbreak\sqrt{\chi_h\chb}$ \cite[equation~5.1.3.8]{authierITC}, the period in depth of the intensity oscillation (twice that for the amplitude), i.e.\ $|Z|a=\pi t/\Lambda_L\ll1$, the Bessel and Kummer functions tend to 1 and $D_h(x)=K\,e^{ikS_P(x,0)}$: a bent crystal then acts only through the phase of the strain field. For a flat symmetric crystal $D_h=K$ over the whole fan, $|x|\le a$. For $\gamma=1$, $K=[ik\chi_h/(2\sin2\theta_B)]\,e^{ik\chi_0t_1/2}$, where $t_1=s_o+s_h$ is the path in the crystal. This is the amplitude obtained by integrating the second Takagi--Taupin equation with the forward wave $D_0$ affected only by refraction and normal absorption, without re-scattering of $D_h$ into $D_0$; the factor $1/\sin2\theta_B$ comes from normalizing the source as $\delta(\tau)$ rather than $\delta(s_h)$. The dynamical result, equation~(\ref{eq:prop_symmetric}), coincides with it at the edges of the fan.

\emph{Origin of the two foci.} The focusing properties are already contained in equation~(\ref{eq:prop_symmetric}). For $|Za|\gg1$ and $|x|\ll a$ the asymptotic form of the Bessel function splits it into two terms with phases $\exp(\mp i k x^2/2q_0)$: a convergent and a divergent cylindrical wave, of paraxial focal distance $q_0=a\sin2\theta_B/\Real\sqrt{\chi_h\chb}$ \cite[equation~5]{GuigayFerrero2013}. A flat crystal therefore has a real focus downstream and a virtual one upstream. Adding the lens term of equation~(\ref{eq:Dx0symmetrical}) moves both: a bent symmetric crystal has one real focus or two, depending on whether $R\cos\theta_B$ is larger or smaller than the effective dynamical focal distance \cite[\S4.1]{GuigayFerrero2013}. The two waves have complex amplitudes $\propto\exp(\pm iZa)$, so that the imaginary part of $Z$ attenuates one and enhances the other. Which one is enhanced depends on the sign of $\Imag(\chi_h\chb)$; we come back to this in Section~\ref{sec:results}.

\subsection{Arbitrary incident field}\label{sec:anytopoint}

\begin{figure}[ht]
\centering
\includegraphics[width=\figwidth]{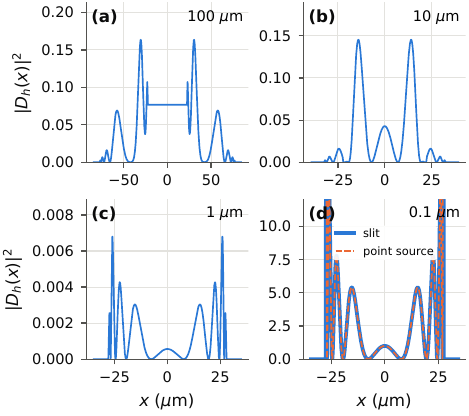}
\caption{Intensity $|D_h(x)|^2$ on the exit surface of a flat symmetric diamond~111 crystal, \SI{155}{\micro\meter} thick, at \SI{17}{\kilo\eV}, illuminated by a plane wave through a slit of width (a) 100, (b) 10, (c) 1 and (d) \SI{0.1}{\micro\meter} on the entrance surface, from equation~(\ref{eq:anyD0}). In (a)--(c) the intensity is on an absolute scale, for a unit incident intensity; in (d) the slit result and the point-source result of equation~(\ref{eq:prop_symmetric}) (dashed) are both normalized to their central maximum. Susceptibilities: \chivals{(-5.0499+0.0015\,i)\times10^{-6}}{(3.2781-0.0039\,i)\times10^{-12}}.}
\label{fig:fig_Du_c111_17_slit}
\end{figure}

For any incident field, equation~(\ref{eq:propagator_integral}) with the finite support of $G$ reads \cite[equation~28]{GuigayFerrero2016}
\begin{equation}\label{eq:anyD0}
    D_h(x) = \int_{\gamma (x-a)}^{\gamma (x+a)} D_\text{inc}(\tau)\, G(x, \tau)\, d\tau .
\end{equation}
This is the expression that makes the crystal a general optical element: $D_\text{inc}$ can be the wavefront delivered by any upstream optics. As an illustration, Fig.~\ref{fig:fig_Du_c111_17_slit} shows the exit field of a flat diamond crystal illuminated by a plane wave through a slit placed against its entrance surface. A wide slit gives a plateau bounded by two fringed edges; when the slit is closed the pattern tends to that of the point source [equation~(\ref{eq:prop_symmetric})], as expected.

\subsection{Point source and propagation after the crystal}
\label{sec:distantp}

\begin{figure}[ht]
\centering
\includegraphics[width=\figwidth]{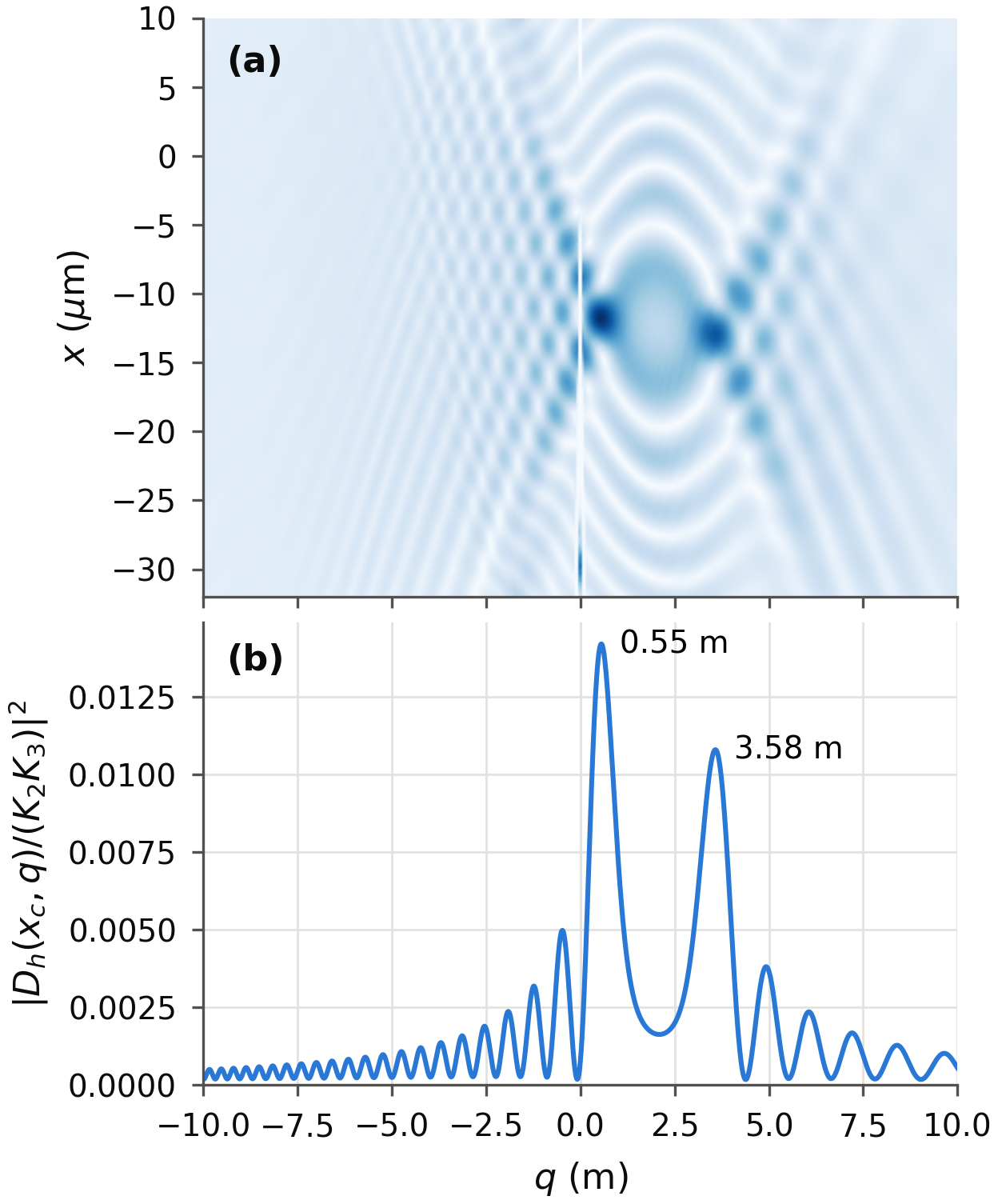}
\caption{Symmetric Si~111 crystal, \SI{250}{\micro\meter} thick, bent to $R=\SI{2}{\meter}$, with a point source at $p=\SI{29}{\meter}$, at \SI{20}{\kilo\eV}. (a) Intensity $|D_h(x,q)/(K_2K_3)|^2$ obtained by computing the exit field with equation~(\ref{eq:anypandq0}) and propagating it numerically to each distance $q$ with the WOFRY Fresnel propagator (intensity raised to the power 0.6 to show the weak fringes). The exit field is sampled over $\pm3a$, with $a$ the half-width of the Borrmann fan, before propagation. (b) On-axis intensity $|D_h(x_c,q)/(K_2K_3)|^2$ from the single-integral expression, equation~(\ref{eq:anypandanyq}). The two dynamical foci appear at the same positions in both. Susceptibilities: \chivals{(-2.4217+0.0094\,i)\times10^{-6}}{(1.6656-0.0171\,i)\times10^{-12}}. The pattern in (a) is not centred at $x=0$: the bent crystal deviates the reflected beam, and the two foci lie at $x_c=-11.8$ and \SI{-13.0}{\micro\meter} \cite[equation~32]{GuigayFerrero2016}; the vertical range shown is centred on them.}
\label{fig_Dq_Si111_20_Dq}
\end{figure}

The field at a distance $q$ downstream is obtained by free-space propagation of the exit field, using the Fresnel propagator in the paraxial approximation \cite[equation~21]{GuigayFerrero2016},
\begin{equation}\label{eq:fresnel}
    D_h(x,q) = \frac{e^{i k q}}{\sqrt{i \lambda q}} \int du~e^{i k \frac{(x-u)^2}{2q}} D_h(u) ,
\end{equation}
which holds also for $q<0$. In a beamline simulation this step can be done numerically by the propagators of the wave-optics code, and intensity maps as a function of $q$ are obtained [Fig.~\ref{fig_Dq_Si111_20_Dq}(a)]. For two cases the crystal and free-space integrals combine into a single integral: (i) a point source on the crystal surface ($p=0$), and (ii) a point source at a distance $p$ upstream.

\emph{Point source on the crystal ($p=0$).} The two integrals [equations~(\ref{eq:propagator_bent}) and~(\ref{eq:fresnel})] combine into a single integral over the fan, folded onto $[0,a]$ because the integrand is even in $u$ apart from the linear phase \cite{GuigayFerrero2016}. The integration variable $u$ plays the role of $x-\tau/\gamma$. Then [ibid., equation~(24), where constant factors and phases are omitted]
\begin{multline}\label{eq:p0anaanyq}
    D_h(x,q) = \left[e^{ik(q+x^2/2q-\phi_c)}\right] \frac{2K}{\sqrt{i\lambda q}} \\
    {}\times\int_{0}^a du\, M\!\left(i\frac{\Omega}{A},1, i A \gamma \frac{a^2-u^2}{\sin^2 2\theta_B}\right)
    e^{i k u^2 / (2 L_e)} \\
    {}\times\cos\!\left[k u \left(\frac{x-x_c}{q} - i \, \omega_\text{im} \right) \right],
\end{multline}
with
$\phi_c=(\mu_1 a^2 - a a_1)/2R$ the constant phase of equation~(\ref{eq:SPcyl}),
$x_c = q\,[\omega_\text{re} - t_1 \sin\theta_1 / (2R)]$ the lateral shift of the pattern [ibid., equation~(25)],
$L_e^{-1}=q^{-1} - \mu_1  R^{-1}$, and $\omega_\text{re}$, $\omega_\text{im}$ the real and imaginary parts of $\omega$.

\emph{Point source at a distance $p$.} The incident field is
\begin{equation}\label{eq:pointsource}
D_\text{inc}(\tau)= \frac{e^{ik\tau^2/2p}}{\sqrt{i \lambda p}}.
\end{equation}
Introduced in equation~(\ref{eq:anyD0}), with the change of variable $u=x-\tau/\gamma$, it gives the field at the exit of the bent crystal \cite[equation~30]{GuigayFerrero2016}
\begin{multline}\label{eq:anypandq0}
    D_h(x) = K \int_{-a}^{a}
    \frac{\gamma\, du}{\sqrt{i \lambda p}}
    \; e^{i k \frac{\gamma^2 (x-u)^2}{2 p}}
	\; M\!\left(i\frac{\Omega}{A}, 1, i A \gamma \frac{a^2-u^2}{\sin^2 2\theta_B}\right) \\
    {}\times e^{i k S_P(x, \tau)} ,
\end{multline}
with $S_P$ evaluated at $\tau=\gamma(x-u)$.
The two integrations combine into [ibid., equation~(31), where constant factors and phases are omitted]
\begin{multline}\label{eq:anypandanyq}
    D_h(x,q) = \left[\frac{e^{ik(q-\phi_c)}}{\sqrt{i}}\right] 2K\,
    e^{i k P_g}\, \gamma
    \sqrt{
    \frac{B_e}{\lambda q p}} \\
    {}\times\int_{0}^a du\, M\!\left(i\frac{\Omega}{A},1, i A \gamma \frac{a^2-u^2}{\sin^2 2\theta_B}\right)\,
    e^{i k u^2 / (2 L_e)} \\
    {}\times\cos\left[k u \left(\frac{(x-x_c) B_e}{q p_e} - i\,\omega_\text{im}\right)\right],
\end{multline}
where the square root is the principal root of the whole fraction ($q$ and $B_e$ change sign for virtual foci), with the effective distances
\begin{align*}
p_e &= \frac{p R}{\gamma^2 (R - p \mu_2) - g p} = \frac{p R}{\gamma^2(R+p/\cos\theta_1)}, \\
q_e &= \frac{q R}{R - q \mu_1 - g q} = \frac{q R}{R-q/\cos\theta_2}, \\
B_e &= \left(\frac{1}{p_e} + \frac{1}{q_e}\right)^{-1}, \qquad
\frac{1}{L_e} = \frac{1}{p_e+q_e} + \frac{g}{R},
\end{align*}
the phase and the lateral shift [ibid., equation~(32)]
\begin{align*}
P_g &= \frac{x^2}{2 q} - \frac{B_e}{2}\left(\frac{x}{q} + \frac{t_1 \sin\theta_1}{2 R} + m \right)^2, \\
x_c &= q\left( \frac{p_e}{B_e}\,\omega_\text{re} + m\frac{p_e}{q_e} - \frac{t_1\sin\theta_1}{2R}\right),
\end{align*}
and $m=R^{-1}(g a + \gamma a_2/2)$.
For $\alpha=0$ the Kummer function is replaced by $J_0(Z \sqrt{a^2 - u^2})$.
The second forms of $p_e$ and $q_e$, from the expressions of $\mu_{1,2}$ in Section~\ref{sec:cylindrical}, are purely geometric: $p_e$ becomes infinite for a source on the Rowland circle, $p=-R\cos\theta_1$ [equation~(\ref{eq:pR})], and $q_e$ for an observation point on the same circle, $q=R\cos\theta_2$ (the geometric focus of a source on the circle). The elastic factor enters equation~(\ref{eq:anypandanyq}) only through $A$, $g$ (in $L_e$ and $m$) and $a_{1,2}$.

The on-axis intensity $|D_h(x_c,q)|^2$, scanned as a function of $q$, locates the foci as its maxima \cite{GuigayFerrero2013, GuigayFerrero2016}. Fig.~\ref{fig_Dq_Si111_20_Dq} compares the two routes for a bent symmetric crystal: the exit field propagated numerically, and the on-axis intensity from equation~(\ref{eq:anypandanyq}). Both show the two dynamical foci, at $q=0.55$ and \SI{3.58}{\meter}.

Neither of them is the geometric focus $q_G$, where the rays from a polychromatic point source converge [equation~(\ref{eq:qgeom}), Section~\ref{sec:nesterets}]; for a symmetric crystal $q_G^{-1}=p^{-1}+2/(R\cos\theta_B)$ \cite{GuigayFerrero2013}, i.e.\ \SI{0.96}{\meter} here, between the two dynamical foci. The different focal distances of a bent Laue crystal are defined and compared in \SIsec{1}.

\section{Computer implementation}
\label{sec:implementation}

The expressions of Section~\ref{sec:Dh} are implemented in Python in three layers: a calculation engine, a WOFRY optical element, and an OASYS widget.

\emph{Calculation engine.} The class \texttt{LaueCrystalFocusing}, distributed in \texttt{wofryimpl} (the package that implements the WOFRY optical elements and propagators), is initialized with the crystal and the geometry: crystal name, Miller indices, bending radius $R$, elastic factor $\rho_\nu$ (input \texttt{poisson\_ratio}; $\rho_\text{eff}$ for an anisotropic plate, Section~\ref{sec:anisotropy}), photon energy, thickness $t$, source distance $p$ and asymmetry angle $\alpha$.
It computes the crystal parameters including the structure factors (with a Debye--Waller factor of 1) and susceptibilities using either the xraylib library \cite{xraylib} or dabax\footnote{
	Since these libraries follow the $e^{+i\omega_\gamma t}$ convention of the International Tables, the code takes the complex conjugates of $\chi_0$, $\chi_h$ and $\chb$ (Section~\ref{sec:results}).}.

The engine offers four calculations:
\begin{enumerate}[label=(\roman*), leftmargin=*, itemsep=1pt, topsep=2pt]
\item the \emph{$x$-scan}, the transverse profile $D_h(x)$ at the crystal exit or at any distance $q$, for a point source at any distance $p$;
\item the \emph{$q$-scan}, the on-axis intensity $|D_h(x_c,q)|^2$ versus distance, which locates the dynamical foci; it is evaluated at the centre $x_c$ of the pattern, which in an asymmetric geometry is not at $x=0$ and depends on $q$;
\item the exit field for an \emph{arbitrary} incident wavefront, equation~(\ref{eq:anyD0});
\item the acceptance and exit profiles, the reflecting power versus the incidence angle and the far-field angular distribution of the reflected beam (Section~\ref{sec:diffractionprofiles}).
\end{enumerate}
The first two select automatically, from the values of $p$ and $q$, the expression that applies (Table~\ref{tab:equations}).

\begin{table}[ht]
\centering
	\caption{Expressions used by the calculation engine. The $x$-scan evaluates them on a grid of $x$ at fixed $q$; the $q$-scan evaluates them versus $q$ at $x=x_c$. GF2016 stands for \cite{GuigayFerrero2016}; the last column gives the equation of GF2016 for $x_c$. Note that the general case, any $D_\text{inc}(\tau)$ and any $p,q$, has no single expression: the incident wavefront is propagated numerically to the crystal, the exit field ($q=0$) is computed [any $D_\text{inc}(\tau)$, $q=0$], and it is then propagated numerically to the distance $q$ with the WOFRY propagators.}
\label{tab:equations}
\begin{tabular}{@{}lccc@{}}
\toprule
Case & This work & GF2016 & $x_c$ \\
\midrule
$p=0$, $q=0$ & (\ref{eq:propagator_bent}) & (23) & $0$ \\
$p=0$, any $q$ & (\ref{eq:p0anaanyq}) & (24) & (25) \\
any $p$, $q=0$ & (\ref{eq:anypandq0}) & (30) & (32), $q\to0$ \\
any $p$, any $q$ & (\ref{eq:anypandanyq}) & (31) & (32) \\
any $D_\text{inc}(\tau)$, $q=0$ & (\ref{eq:anyD0}) & (28) & --- \\
\bottomrule
\end{tabular}
\end{table}

\emph{Numerical aspects.} The symmetric case ($\alpha=0$) uses the Bessel function $J_0$ (SciPy) and the other cases the Kummer function $M$, evaluated with the arbitrary-precision library mpmath (Section~\ref{sec:limits}). The Kummer factor depends on the integration variable only, not on $x$ or $q$; it is computed once per crystal configuration and reused for all the points of a scan or of a map. This makes a $q$-scan of a thousand points a matter of a second on a laptop, where the direct evaluation takes minutes. The integrals are computed with the trapezoidal rule on a uniform grid of $N$ points across the Borrmann fan, on which the special function is evaluated once; $N$ is a user parameter, and the computing time is proportional to $N$ times the number of output points. $N$ must resolve the oscillations of the integrand: the Pendell\"osung oscillations of the Bessel or Kummer function, about $t/\Lambda_L$ periods across the fan (Section~\ref{sec:pointsource}), and the quadratic phases, which oscillate faster for thick crystals, wide transverse windows and observation distances far from the foci. About ten points per period are sufficient. For the angular distributions, which are Fourier transforms of the exit field, a second condition applies: the alias period $\lambda N/2a$ must exceed the angular window. Since the fan width $2a$ grows with $|\alpha|$, this requires $N=78750$ for the \SI{2.5}{\milli\meter} crystals of Fig.~\ref{fig:id11} at $|\alpha|\ge55^\circ$ (26250 for smaller asymmetries).

\emph{Convergence.} An insufficient sampling produces aliased profiles that can look plausible, so that the convergence should always be checked. In practice, a run with an estimated $N$ is repeated with a slightly larger value, e.g.\ $1.1N$: aliased profiles change markedly with $N$, so that if the two results do not differ significantly the calculation can be considered converged; otherwise $N$ is increased (e.g.\ doubled) and the test repeated. For instance, for the exit field of Fig.~\ref{fig:Wang2026fig2} at $t=15\Lambda_L$, $N=1000$ gives a wrong profile, while $N=2000$ and 8000 give errors of 2\% and 0.1\% of the maximum, in 0.5 and \SI{2}{\second} for 1201 output points. The test with $1.1N$ detects this: the differences between the profiles computed with $N$ and $1.1N$ are 100\%, 2\% and less than 0.1\% of the maximum for $N=1000$, 2000 and 8000, close to the actual errors. The default, $N=1000$, is sufficient for most figures of this paper (crystals of a few Pendell\"osung periods); thicker crystals or wider windows need more, up to 8000 for Figs.~\ref{fig:Wang2026fig2} and~S3 and 10000 for the profiles of Section~\ref{sec:diffractionprofiles}.

\emph{Optical element.} The class \texttt{WOLaueCrystal1D} wraps the engine as a WOFRY beamline component and returns a WOFRY one-dimensional wavefront. It works in two modes. In the first, the source is the internal point source at distance $p$, and the single-integral expressions of Table~\ref{tab:equations} give the field at the requested distance $q$. In the second, the element receives the wavefront produced by the upstream elements and applies equation~(\ref{eq:anyD0}); the output is the field on the exit surface, on the same absolute scale as the input amplitude and sampled on a user-defined grid (a number of points over $\pm a$ times a factor about the centre of the fan, or over a fixed half-width), to be transported downstream with the WOFRY propagators and combined with slits, lenses or mirrors. This general mode makes the crystal usable with any WOFRY source (Gaussian beams, undulator emission, coherent modes). Combined with the WOFRY wavefront toolbox (tilt and mirror of the wavefront), it can also model crystals in sequence, as the pair of Section~\ref{sec:LLoptimization} (\SIsec{5.6} and workspace \texttt{ID11\_LaueLaue\_monochromator.ows}). The optical element uses SI units, as the rest of WOFRY.

\begin{figure}[ht]
\centering
\includegraphics[width=\figwidthwide]{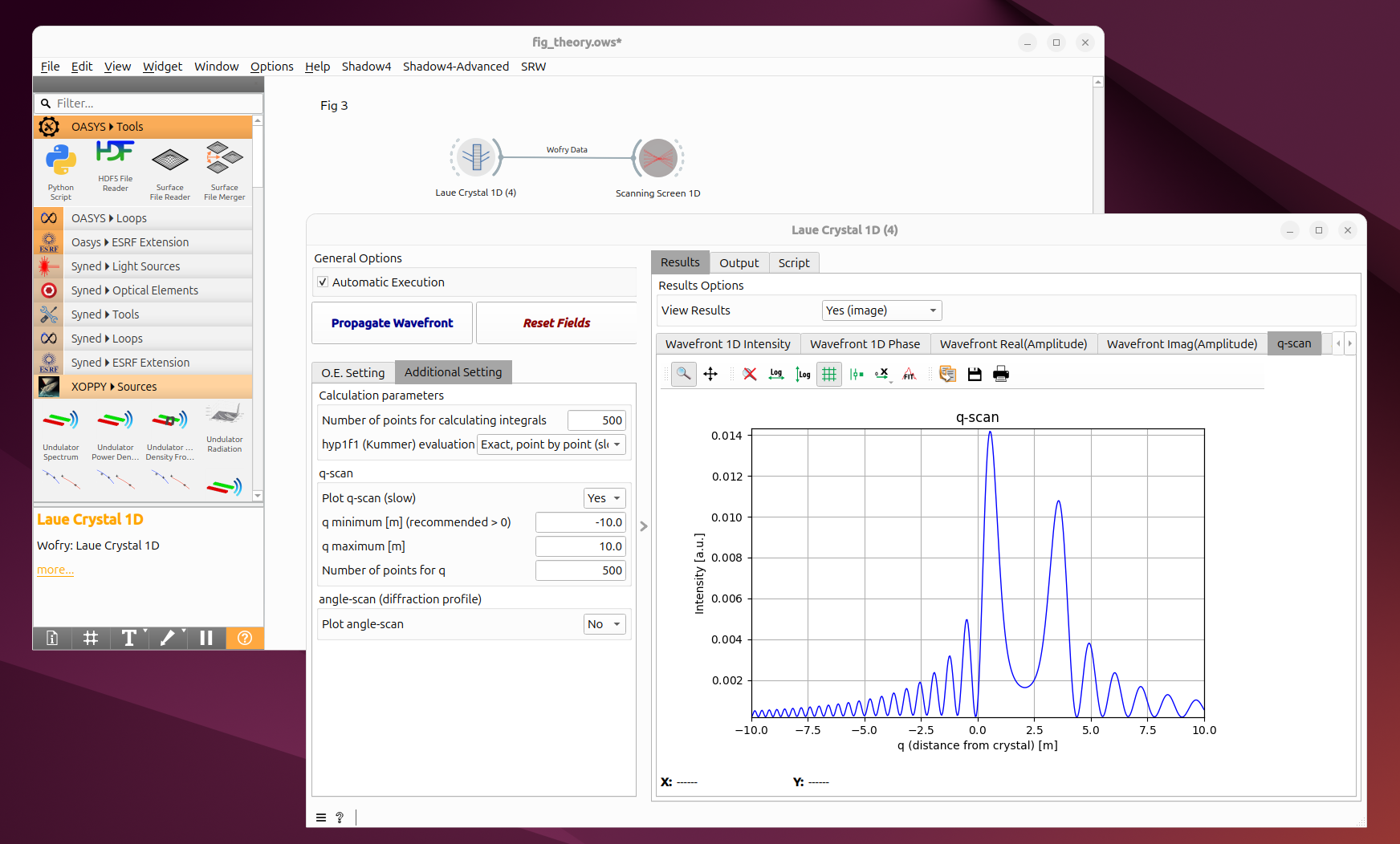}
\caption{The ``Laue Crystal 1D'' widget in OASYS, connected to a scanning screen. The parameters are those of the symmetric case at \SI{20}{\kilo\eV} of \citeasnoun{GuigayFerrero2016} (Si~111, $t=\SI{250}{\micro\meter}$, $R=\SI{2}{\meter}$, $p=\SI{29}{\meter}$, $\alpha=0$); the $q$-scan shows the two dynamical foci at $q\approx0.55$ and \SI{3.58}{\meter}.}
\label{fig:oasys}
\end{figure}

\emph{User interface.} A widget ``Laue Crystal 1D'' in the WOFRY add-on of OASYS \cite{codeOASYS} gives access to all the parameters and displays the intensity and phase of the output wavefront. Like the other WOFRY widgets, it generates a Python script that reproduces the calculation, which is convenient for parametric scans and batch runs. Fig.~\ref{fig:oasys} shows the widget in an OASYS workspace.

\section{Validation against published calculations}
\label{sec:results}

We compare the code with three sets of published results: the propagated intensity maps of \citeasnoun{Nesterets2008}, the asymmetric bent crystals of \citeasnoun{GuigayFerrero2016}, and the exit aperture and virtual foci of \citeasnoun{Wang2024} and \citeasnoun{Wang2026}. The first and the last were obtained by their authors with independent methods. Three further comparisons are reported in the supporting information: the wavefield inside the crystal of \citeasnoun{Nesterets2008} (\SIsec{2.1}), the strongly asymmetric flat crystal of \citeasnoun{Kohn2000} (\SIsec{2.2}) and the symmetric bent crystals of \citeasnoun{GuigayFerrero2013} and \citeasnoun{guigaySanchezdelrio2022} (\SIsec{3}). The published calculations omit the constants $K_2K_3$ of the propagator; for comparison, the intensities are shown as $|D_h/(K_2K_3)|^2$, here and in the supporting information.

Table~\ref{tab:summary} summarizes the comparison of focal positions and focal widths. The positions agree within about 1\% in most cases and about 3\% in the worst, and the widths within 6\%, with the exception of two published widths that we believe to be in error (Section~\ref{sec:benchmarking}). The \emph{intensities} at the foci, however, differ systematically from the published ones for the cases at 8.3 and \SI{20}{\kilo\eV} of \citeasnoun{GuigayFerrero2013} and \citeasnoun{GuigayFerrero2016}. The origin is the convention of the susceptibilities. The propagator of Section~\ref{sec:theory} is written for $e^{-i\omega_\gamma t}$, whereas the tabulated structure factors follow $e^{+i\omega_\gamma t}$: $\chi_0$, $\chi_h$ and $\chb$ must all three be replaced by their complex conjugates, which gives $\Imag\chi_0>0$ and $\Imag(\chi_h\chb)<0$ for silicon. All the calculations of this paper use this consistent set; the values are given in the figure captions. The published curves at 8.3 and \SI{20}{\kilo\eV} are reproduced instead by a mixed set, in which $\chi_0$ is conjugated and $\chi_h\chb$ is not. The normal absorption is then correct but the anomalous (Borrmann) absorption is reversed, which exchanges the weights of the two dynamical foci and changes their positions only slightly. The analysis, the comparison of the two sets and the corrected intensities are given in \SIsec{3}. The following subsections give the details.

\begin{table}[ht]
\centering
\caption{Focal positions $q$ (mm) and, where available, full widths at half maximum of the focal profiles (\si{\micro\meter}, in parentheses) from the literature and from this work. Published values read from a figure are marked with $\approx$. Published widths in red are, in our opinion, in error (Section~\ref{sec:benchmarking} and \SIsec{4}). The cases of \citeasnoun{GuigayFerrero2013} and \citeasnoun{guigaySanchezdelrio2022} are discussed in \SIsec{3}.}
\label{tab:summary}
\begin{tabular}{@{}lll@{}}
\toprule
Case & Published & This work \\
\midrule
\multicolumn{3}{@{}l}{\citeasnoun{Nesterets2008}, \SI{80}{\kilo\eV}, $t=\SI{1}{\milli\meter}$, $R=\SI{2}{\meter}$, $p=\SI{20}{\meter}$} \\
$\alpha=0.7^\circ$ & $\approx900$ & 891 \\
\midrule
\multicolumn{3}{@{}l}{\citeasnoun{GuigayFerrero2016}, \SI{80}{\kilo\eV}, $t=\SI{1}{\milli\meter}$, $R=\SI{2}{\meter}$} \\
$p=0$, $\alpha=0$ & 1675 (0.55) & 1674 (0.52) \\
 & 2466 (0.80) & 2469 (0.78) \\
$p=0$, $\alpha=+0.05^\circ$ & 1679 (0.52) & 1678 (0.53) \\
$p=0$, $\alpha=-0.05^\circ$ & 2458 (0.80) & 2459 (0.79) \\
$p=\SI{20}{\meter}$, $\alpha=0.25^\circ$ & 1470 ({\color{red}0.40}) & 1471 (0.58) \\
$p=\SI{20}{\meter}$, $\alpha=0.75^\circ$ & 823.5 ({\color{red}0.23}) & 824 (0.54) \\
\midrule
\multicolumn{3}{@{}l}{\citeasnoun{GuigayFerrero2016}, \SI{20}{\kilo\eV}, $t=\SI{250}{\micro\meter}$, $R=\SI{2}{\meter}$, $p=\SI{29}{\meter}$} \\
$\alpha=0$ & 550.5 (2.49) & 554 (2.43) \\
 & 3556.5 (2.75) & 3580 (2.72) \\
$\alpha=+2^\circ$ & 422 (2.25) & 431 (2.30) \\
$\alpha=-2^\circ$ & 3723 (2.57) & 3711 (2.53) \\
\midrule
\multicolumn{3}{@{}l}{\citeasnoun{Wang2024}, Si~311, \SI{28.8}{\kilo\eV}, $p=\SI{22}{\meter}$, $t=1$, \SI{0.5}{\milli\meter} (virtual foci)} \\
$R=\SI{-2}{\meter}$, $\alpha=3.102^\circ$ & $-1038.5$, $-1025.5$ & $-1039$, $-1026$ \\
$R=\SI{-5}{\meter}$, $\alpha=2.641^\circ$ & $-2722$, $-2476$ & $-2723$, $-2480$ \\
\midrule
\multicolumn{3}{@{}l}{\citeasnoun{GuigayFerrero2013}, \SI{20}{\kilo\eV}, $p=\SI{29.7}{\meter}$, $R$ matched to $q$} \\
$t=\SI{200}{\micro\meter}$ & $\approx500$ & 508 \\
$t=\SI{300}{\micro\meter}$ & $\approx820$ & 847 \\
\midrule
\multicolumn{3}{@{}l}{\citeasnoun{guigaySanchezdelrio2022}, $t=\SI{250}{\micro\meter}$, $R=\SI{1}{\meter}$, $p=\SI{50}{\meter}$} \\
\SI{8.3}{\kilo\eV} & 651, 1330 & 652, 1329 \\
\SI{17}{\kilo\eV} & 625, 1372 & 627, 1372 \\
\bottomrule
\end{tabular}
\end{table}

\subsection{Propagated intensity maps}
\label{sec:nesterets}

\citeasnoun{Nesterets2008} computed the wavefield of bent Laue crystals via the numerical solution of the Takagi--Taupin equations and propagation using the Fresnel integral. They presented two-dimensional intensity maps of the beam propagating behind a Si~111 crystal \SI{1}{\milli\meter} thick at \SI{80}{\kilo\eV} with a point source at $p=\SI{20}{\meter}$.
This is a natural test of the crystal as a beamline element. In our case we compute the exit field with equation~(\ref{eq:anypandq0}) and transport it with the WOFRY Fresnel propagator. 

\begin{figure}[ht]
\centering
\includegraphics[width=\figwidth]{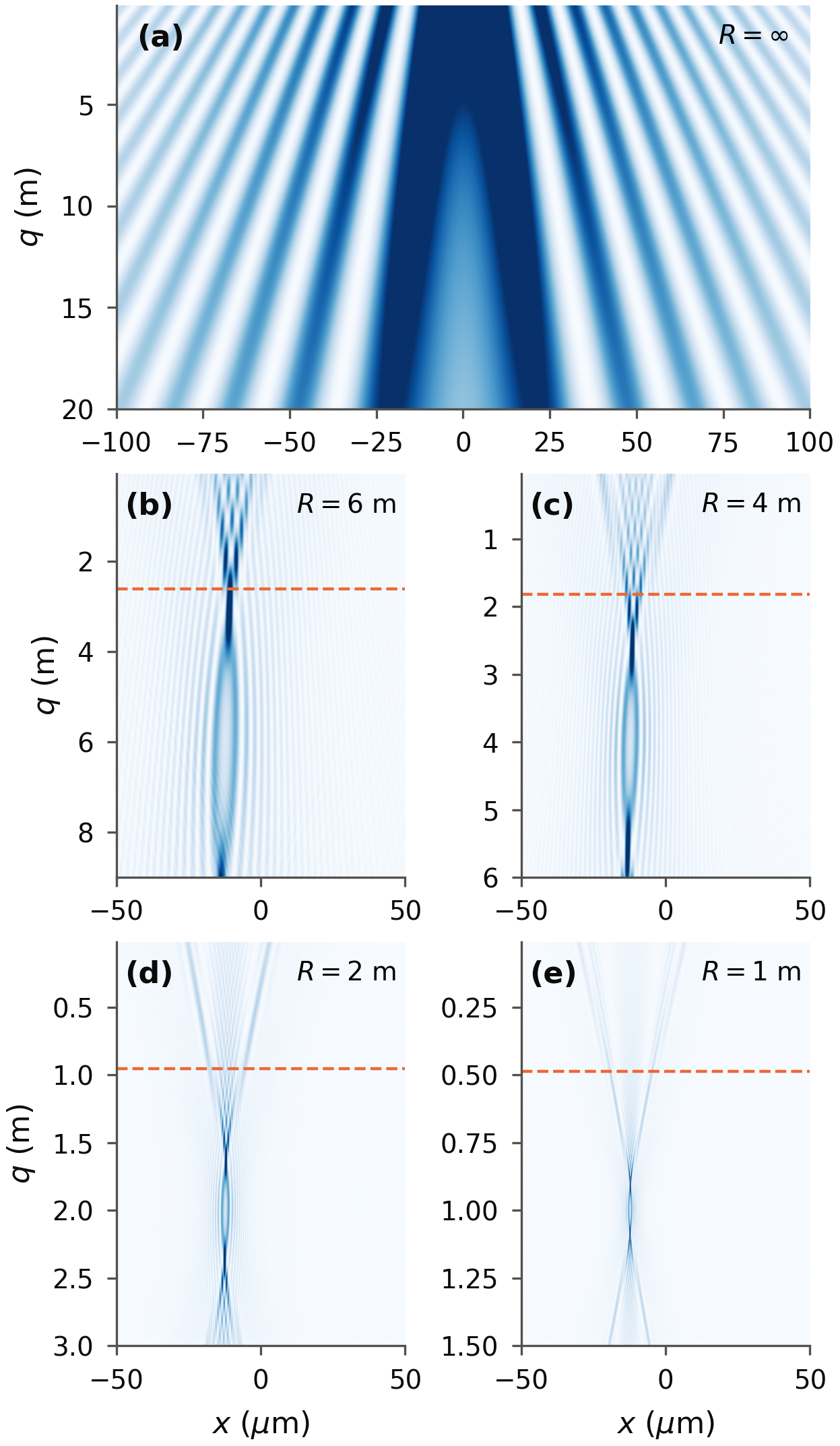}
\caption{Intensity behind a symmetric Si~111 crystal, \SI{1}{\milli\meter} thick, at \SI{80}{\kilo\eV}, with a point source at $p=\SI{20}{\meter}$, as a function of the transverse position $x$ and of the distance $q$ from the crystal [cases of Fig.~3 of \citeasnoun{Nesterets2008}]: (a) flat crystal; (b)--(e) $R=6$, 4, 2 and \SI{1}{\meter}. Note the different ranges of $q$. In (b)--(e) the exit field is propagated with the WOFRY Fresnel propagator; in (a), where the diverging beam leaves the sampled window, the single-integral expression, equation~(\ref{eq:anypandanyq}), is used. The exit field is sampled over $\pm3a$, with $a$ the half-width of the Borrmann fan, before propagation. Dashed lines: position of $q_G$, equation~(\ref{eq:qgeom}). The colour scale of each panel saturates at half its maximum. Susceptibilities: \chivals{(-1.5057+0.0003\,i)\times10^{-7}}{(6.4173-0.0033\,i)\times10^{-15}}.}
\label{fig:NW2008fig3}
\end{figure}

Fig.~\ref{fig:NW2008fig3} corresponds to their Fig.~3: symmetric crystals, flat and bent to $R=6$, 4, 2 and \SI{1}{\meter}, for which $q_G=2.608$, 1.818, 0.952 and \SI{0.488}{\meter}. As they report, the flat crystal does not focus at these distances, and each bent crystal produces a dynamical focus that does not coincide with the geometric one: it lies 12\% beyond it for $R=\SI{6}{\meter}$ (on-axis maximum at \SI{2.93}{\meter}) and increasingly beyond it for smaller radii (\SI{2.5}{\meter} for $R=\SI{4}{\meter}$; 1.62 and \SI{2.39}{\meter}, two maxima of nearly equal height, for $R=\SI{2}{\meter}$; and \SI{0.9}{\meter} for $R=\SI{1}{\meter}$). The maps show the two-focus structure of the symmetric case, with the two branches of the pattern crossing twice.

\begin{figure}[ht]
\centering
\includegraphics[width=\figwidth]{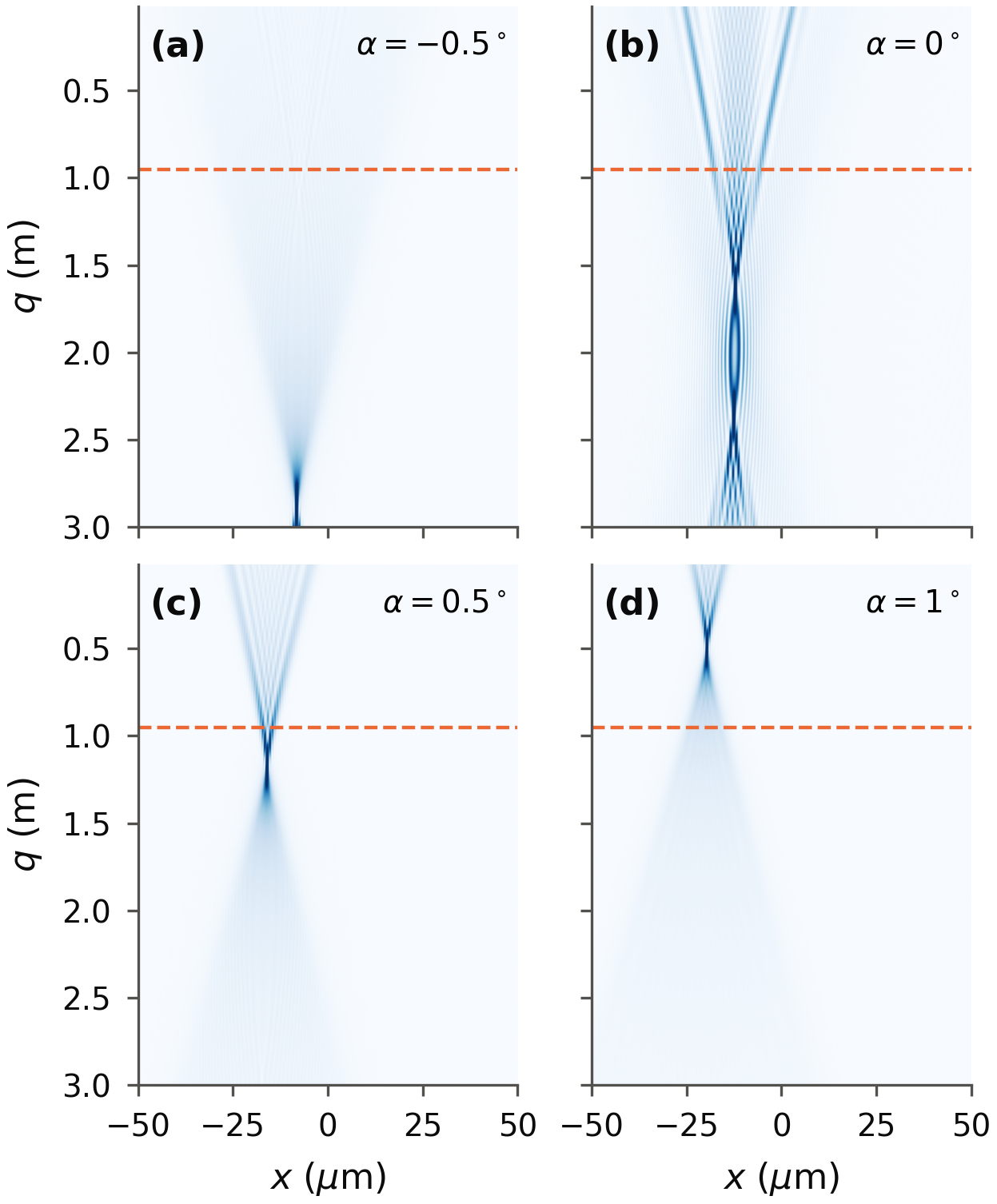}
\caption{As Fig.~\ref{fig:NW2008fig3}, for $R=\SI{2}{\meter}$ and asymmetry angles (a) $-0.5^\circ$, (b) $0$, (c) $0.5^\circ$ and (d) $1^\circ$ [cases of Fig.~5 of \citeasnoun{Nesterets2008}]. Dashed line: geometric focus, $q_G=\SI{0.952}{\meter}$. The exit field is sampled over $\pm3a$, with $a$ the half-width of the Borrmann fan, before propagation. The colour scale of each panel saturates at 30\% of its maximum.}
\label{fig:NW2008fig5}
\end{figure}

Fig.~\ref{fig:NW2008fig5} corresponds to their Fig.~5: $R=\SI{2}{\meter}$ and asymmetry angles $\alpha=-0.5^\circ$, $0$, $0.5^\circ$ and $1^\circ$. The asymmetry removes one of the two foci and moves the other: away from the crystal for negative $\alpha$ (\SI{2.9}{\meter} for $-0.5^\circ$) and towards it for positive $\alpha$ (1.16 and \SI{0.49}{\meter} for $0.5^\circ$ and $1^\circ$). The dynamical focus can thus be brought onto the geometric one, which is the condition sought for a polychromatic beam. We find the coincidence at $\alpha=0.65^\circ$ ($q_\text{dyn}=\SI{0.958}{\meter}$); for $\alpha=0.7^\circ$, the value retained by \citeasnoun{Nesterets2008}, the on-axis maximum is at \SI{0.89}{\meter}, where they report \SI{0.9}{\meter}.

The dashed lines of Figs.~\ref{fig:NW2008fig3} and~\ref{fig:NW2008fig5}, like the horizontal lines of the figures of \citeasnoun{Nesterets2008}, mark the focus given by equation~(5) of \citeasnoun{Nesterets2008}
\begin{equation}\label{eq:qgeom}
\frac{\cos\theta_2}{q_G} = \frac{\cos\theta_1}{p} + \frac{2}{R}.
\end{equation}
We call it the geometric focus $q_G$: the rays from a polychromatic point source, each reflected at the energy that satisfies the Bragg condition at its point of incidence, converge at $q_G$ (a virtual focus, upstream of the crystal, when $q_G<0$). Three other focal distances are used in the literature. The dynamical focus $q_\text{dyn}$, the maximum of the on-axis intensity computed here [the ``diffraction focus'' of \citeasnoun{Nesterets2008}], is the focus of a monochromatic beam produced by dynamical diffraction in the Borrmann fan; it cannot in general be described by a simple lens equation \cite{guigaySanchezdelrio2022}. The single-ray focus $q_S$ is where the energy components of one polychromatic ray converge: they meet the Bragg condition at different depths in the bent crystal and leave it in different directions \cite[equation~17]{PengQi2021}; see also \citeasnoun{PengQi}. It was introduced by \citeasnoun{Schulze1998}, and \citeasnoun{Nesterets2008}, who call it the ``polychromatic focus'' (their equation~7), regard it as an approximation of the dynamical focus. The coincidence $q_S=q_G$, obtained by choosing the asymmetry angle, is the ``magic condition'' used in bent Laue monochromators \cite{Martinson, PengQi2021}. Finally, the crystal lens equation of \citeasnoun{guigaySanchezdelrio2022} gives the focus $q_\text{CLE}$ of a monochromatic beam by a thin crystal, to which $q_\text{dyn}$ tends when the thickness tends to zero. These focal distances are defined and compared in \SIsec{1}.

Fig.~2 of \citeasnoun{Nesterets2008} displays the intensity inside the crystal. It cannot be measured, but it follows from our expressions: for a constant strain gradient the field at a depth $z$ does not depend on the crystal beyond $z$, so that it is, approximately, the exit field of a crystal of thickness $z$. The approximation neglects the dependence of the displacement field on the position of the neutral plane, which adds a uniform strain. Its measurable counterpart is the intensity recorded at a fixed distance behind a wedge-shaped crystal (a crystal of linearly varying thickness), computed by \citeasnoun{Kohn2000} for a flat, strongly asymmetric crystal. Both maps are reproduced in \SIsec{2}. 

\subsection{Asymmetric bent crystals}
\label{sec:benchmarking}

\begin{figure}[ht]
\centering
\includegraphics[width=\figwidth]{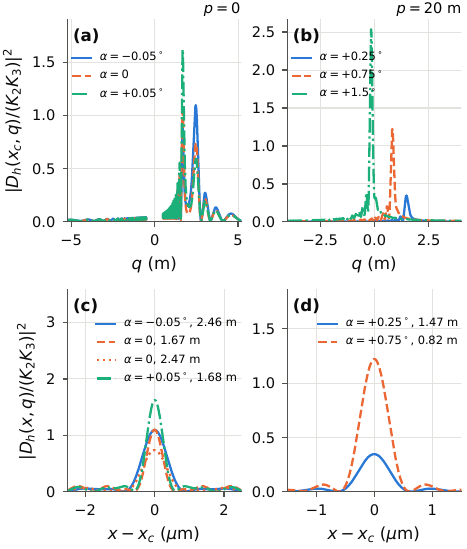}
\caption{Si~111, \SI{1}{\milli\meter} thick, $R=\SI{2}{\meter}$, at \SI{80}{\kilo\eV} [cases of Figs.~2 and~3 of \citeasnoun{GuigayFerrero2016}]. (a), (b) On-axis intensity versus $q$ for a source at $p=0$ and at $p=\SI{20}{\meter}$. (c), (d) Transverse profiles at the foci indicated in the legends. In (a) the region $|q|<\SI{0.5}{\meter}$, where the integrand oscillates very strongly, is not calculated; it contains no focus. Susceptibilities: \chivals{(-1.5057+0.0003\,i)\times10^{-7}}{(6.4173-0.0033\,i)\times10^{-15}}.}
\label{fig:GF2016figs23}
\end{figure}

The formalism used in this paper was developed by \citeasnoun{GuigayFerrero2016}, who applied it to the crystal of \citeasnoun{Nesterets2008}, Si~111 \SI{1}{\milli\meter} thick at \SI{80}{\kilo\eV} bent to $R=\SI{2}{\meter}$, with a monochromatic point source on the crystal ($p=0$) or at $p=\SI{20}{\meter}$ and small asymmetry angles (their Figs.~2 and~3), and to a thinner crystal at \SI{20}{\kilo\eV} (their Figs.~4--6). Fig.~\ref{fig:GF2016figs23} shows our calculation of the first set. The agreement is quantitative: the focal positions coincide with the published ones within 0.15\%, and the widths of the focal profiles for $p=0$ within 6\% (Table~\ref{tab:summary}).
For $p=0$ and $\alpha=0$ the two foci have comparable intensities, and an asymmetry as small as $\pm0.05^\circ$ is enough to favour one or the other.
For $p=\SI{20}{\meter}$ a single focus dominates and moves towards the crystal when $\alpha$ increases. For $\alpha=1.5^\circ$ no real focus is left, as noted by \citeasnoun{GuigayFerrero2016}; extending the scan to negative distances shows where it has gone: a strong virtual focus at $q\approx\SI{-0.15}{\meter}$.
The exception is the focal widths for $p=\SI{20}{\meter}$: we find 0.58 and \SI{0.54}{\micro\meter} for $\alpha=0.25^\circ$ and $0.75^\circ$, where \citeasnoun{GuigayFerrero2016} quote 0.40 and \SI{0.23}{\micro\meter} (caption of their Fig.~3). The focal positions and the peak intensities of these two cases agree with the published ones, and so do all the other widths, at \SI{80}{\kilo\eV} with $p=0$ and at \SI{20}{\kilo\eV}. Our widths are confirmed by an independent numerical propagation of the exit field with WOFRY, and they are the same with both sets of susceptibilities, which give practically identical curves at this energy. We therefore believe that the published widths result from an error in the calculation of these transverse profiles, unrelated to the susceptibilities; the analysis is given in \SIsec{4}.

\begin{figure}[ht]
\centering
\includegraphics[width=\figwidth]{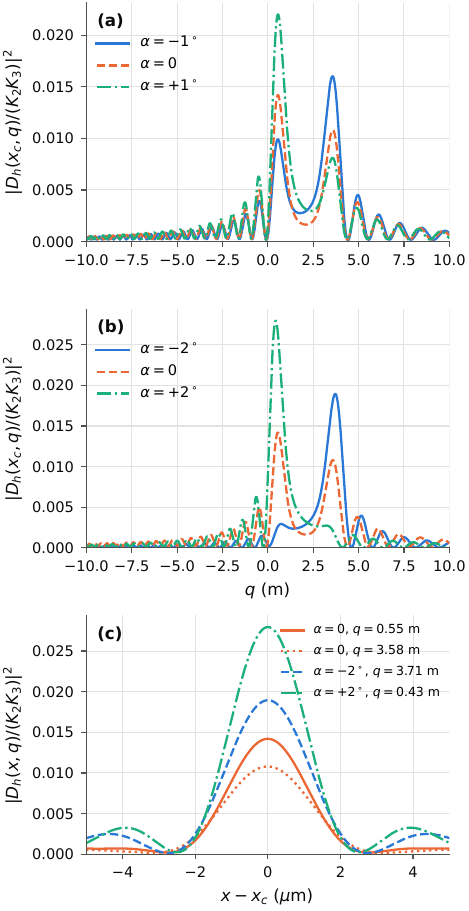}
\caption{Si~111, \SI{250}{\micro\meter} thick, $R=\SI{2}{\meter}$, $p=\SI{29}{\meter}$, at \SI{20}{\kilo\eV} [cases of Figs.~4--6 of \citeasnoun{GuigayFerrero2016}]. (a), (b) On-axis intensity versus $q$ for $\alpha=0,\pm1^\circ$ and $0,\pm2^\circ$. (c) Transverse profiles at the two foci for $\alpha=0$ and at the main focus for $\alpha=\pm2^\circ$. Susceptibilities: \chivals{(-2.4217+0.0094\,i)\times10^{-6}}{(1.6656-0.0171\,i)\times10^{-12}}.}
\label{fig:GF2016figs46}
\end{figure}

The second set of examples of \citeasnoun{GuigayFerrero2016} (their Figs.~4--6) is for a thinner crystal (\SI{250}{\micro\meter}) at \SI{20}{\kilo\eV}, with $R=\SI{2}{\meter}$ and $p=\SI{29}{\meter}$. Our results are in Fig.~\ref{fig:GF2016figs46}. The focal positions and widths agree with the published ones (Table~\ref{tab:summary}), with two remarks.

First, the legends of the $q$-scans in Figs.~4 and~5 of \citeasnoun{GuigayFerrero2016} are interchanged ($\alpha\leftrightarrow-\alpha$).
This follows from that paper itself: its Fig.~6 shows the profiles at the foci of its Fig.~5 with the same peak heights and the opposite labels; the caption of its Fig.~6 places the focus at $q=\SI{422}{\milli\meter}$ for $\alpha=2^\circ$ (peak intensity 0.021) and at \SI{3723}{\milli\meter} for $\alpha=-2^\circ$; and its text states that the focus moves towards smaller $q$ for $\alpha>0$. We find the same (431 and \SI{3711}{\milli\meter}). The sign of $\alpha$ is the same in both works, as the agreement at \SI{80}{\kilo\eV} shows.

Second, the relative heights of the two foci differ. For $\alpha=0$ we find the first focus about 30\% stronger than the second, whereas \citeasnoun{GuigayFerrero2016} show the second slightly stronger. The cause is the sign of the imaginary part of $\chi_h\chb$ used in their calculations (\SIsec{3}). The calculations of \citeasnoun{GuigayFerrero2016} at \SI{80}{\kilo\eV} are not affected. The same mixed set was used in the numerical calculations of \citeasnoun{GuigayFerrero2013} for symmetric crystals (\SIsec{3.3}), but not in those of \citeasnoun{guigaySanchezdelrio2022} (\SIsec{3.5}); the theory of both papers is not affected. 

\subsection{Virtual foci}
\label{sec:wang}

\citeasnoun{Wang2026} [see also \citeasnoun{Wang2024}] developed, from the same Takagi--Taupin equations, an analytical description of cylindrically bent Laue crystals that separates the diffracted wave into geometric, kinematical and higher-order-scattering contributions. We compare some of their final results with ours.

Their sign conventions differ from ours: $\alpha=-\alpha_\text{W}$ and $R=-R_\text{W}$ (the subscript W denotes their values). The difference in $\alpha$ comes from the orientation of the angles: they measure the directions of the incident and reflected rays counterclockwise from the inward normal, $\theta_{1,2}=\alpha_\text{W}\mp\theta_B$, whereas $\theta_{1,2}=\alpha\pm\theta_B$ in our convention (Table~\ref{tab:symbols}). In their examples the source faces the concave side of the crystal ($R_\text{W}>0$, i.e.\ $R<0$).
In the following, the values are given in our convention.
Their examples are for Si~311 at \SI{28.814}{\kilo\eV} ($\theta_B=7.55^\circ$, Pendell\"osung period $\Lambda_L=\SI{89}{\micro\meter}$), a point source at $p=\SI{22}{\meter}$, $R=\SI{-2}{\meter}$ and an elastic constant of 0.22, which they call the Poisson ratio and which is our $\rho_\nu$ (Section~\ref{sec:cylindrical}). The asymmetry angle $\alpha=3.102^\circ$ was chosen by \citeasnoun{Wang2024} to satisfy the magic condition $q_S=q_G$ (Section~\ref{sec:nesterets} and \SIsec{1}).
In this geometry the monochromatic foci are \emph{virtual}: they appear as maxima of $|D_h(x_c,q)|^2$ at negative $q$.

\begin{figure}[ht]
\centering
\includegraphics[width=\figwidth]{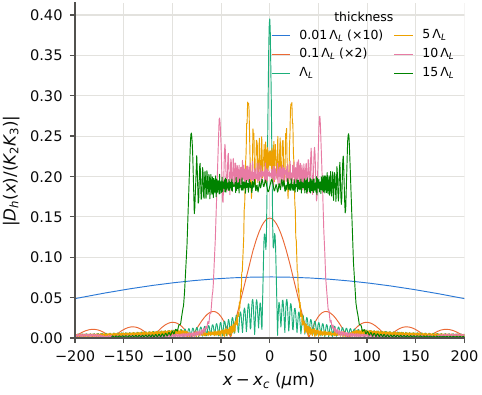}
\caption{Modulus of the amplitude on the exit surface of a bent Si~311 crystal at \SI{28.814}{\kilo\eV} ($R=\SI{-2}{\meter}$, $\alpha=3.102^\circ$, $p=\SI{22}{\meter}$, $\rho_\nu=0.22$) for the thicknesses indicated, in units of $\Lambda_L=\SI{89}{\micro\meter}$ [case of Fig.~2 of \citeasnoun{Wang2026}, where $\alpha_\text{W}=-\alpha$ and $R_\text{W}=-R$]. The two thinnest cases are magnified. Susceptibilities: \chivals{(-1.1638+0.0021\,i)\times10^{-6}}{(2.3093-0.0143\,i)\times10^{-13}}.}
\label{fig:Wang2026fig2}
\end{figure}

Fig.~\ref{fig:Wang2026fig2} corresponds to their Fig.~2. It shows the modulus of the amplitude (not the intensity, as in the other figures) on the exit surface [equation~(\ref{eq:anypandq0})] for thicknesses from $0.01\Lambda_L$ to $15\Lambda_L$. For thicknesses of several $\Lambda_L$ the profile is a flat top with fringed edges, whose width grows linearly with $t$ and (full width at half the plateau level) agrees within 7\% with the effective aperture given by \citeasnoun{Wang2026}; at $t=\Lambda_L$ it is still a narrow central peak, and for $t\ll\Lambda_L$ it is broad. The profiles are plotted against $x-x_c$, $x_c$ being the lateral shift \cite[equation~32]{GuigayFerrero2016} at $q\to0$. They reproduce those of Fig.~2 of \citeasnoun{Wang2026} in shape, width and fringe structure, from the broad profile of the thinnest crystal to the flat top of the thickest.

Their Fig.~3, the position of the virtual focus versus the asymmetry angle for $t=0.5$ and \SI{1}{\milli\meter}, is reproduced in \SIsec{2.3} (Fig.~S3 and Table~S2). Our foci follow the kinematical focal length $f_\text{km}$ of \citeasnoun{Wang2026} with the deviations that they describe for their full-wave calculations, including the splitting of the focus into two near $\alpha=0$, and the relative intensities of the two foci agree with theirs within one percentage point. For the cases of the companion paper \citeasnoun{Wang2024} we find the foci within 0.2\% of the published values.

\section{Diffraction profiles for bent crystals}
\label{sec:diffractionprofiles}

The diffraction profile, reflecting power versus angle for a monochromatic incident wave, is the classical way of characterizing a crystal. For a flat crystal it is easily defined: an incident monochromatic plane wave is diffracted into another plane wave, and both directions are well defined. A bent crystal does not reflect a plane wave into a plane wave, and the profiles versus the incident and the exit angle must be computed separately (Section~\ref{sec:twoprofiles}).

A related quantity is the rocking curve, measured with two crystals, identical or not: the first one prepares the beam and the second one is rotated with respect to it, and the measured curve is the correlation of the profiles of the two crystals (Section~\ref{sec:LLoptimization}).

\subsection{The acceptance and exit diffraction profiles}\label{sec:twoprofiles}

Two angular distributions are distinguished, one for each angle. Both angles are measured as deviations from the Bragg condition corrected for refraction: $\Tin$ for the incident wave and $\Tout$ for the reflected one, the latter measured from the direction of the reflected beam, with the sign of the far-field position $x/q$. The \emph{acceptance diffraction profile}, or acceptance, is the reflecting power as a function of the deviation $\Tin$ of the incident wave. It is measured with a \emph{test wave} $D_\text{inc}(\tau)$ of unit modulus, whose angle with the crystal is scanned. A rotation by $\Tin$ multiplies the integrand of equation~(\ref{eq:anyD0}) by the phase factor $e^{ik\Tin\tau}$, which can be attributed either to the propagator, $G(x,\tau)\,e^{ik\Tin\tau}$ (rotation of the crystal), or to the incident wave, $D_\text{inc}(\tau)\,e^{ik\Tin\tau}$ (rotation of the beam): the two scans are equivalent. The reflecting power, ratio of the reflected to the incident power, is then
\begin{equation}\label{eq:acceptanceFlat}
	\mathcal{R}(\Tin) = \frac{1}{\gamma} \left| \int_{\gamma (x-a)}^{\gamma (x+a)} D_\text{inc}(\tau)\, e^{ik\Tin\tau}\, G(x, \tau)\, d\tau \right|^2,
\end{equation}
where the factor $1/\gamma$ accounts for the different cross sections of the two beams. In general the right-hand side depends also on the exit point $x$; the test wave is chosen so that it does not, i.e.\ so that the whole crystal works at the same deviation $\Tin$. For a flat crystal it is a plane wave, $D_\text{inc}=1$; for a bent crystal it is a wave matched to the curvature of the diffracting planes (Section~\ref{sec:bentprofiles}).

The \emph{exit profile} $\mathcal{R}(\Tout)$ is the reflecting power as a function of the direction $\Tout$ of the reflected beam. It is computed from the field $D_h(x)$ on the exit surface for a point source on the entrance surface, equation~(\ref{eq:propagator_bent}). The angular distribution of the reflected beam is obtained in the far field. At a distance $q$ large enough for the Fraunhofer regime, the intensity depends on the position only through the angle $\Tout=x/q$, and the profile is the same at any such distance.
Fraunhofer propagation of $D_h$ to the distance $q$ being proportional to a Fourier transform, the far field is $|D(x,q)|^2=\left|(i\lambda q)^{-1/2}\int d\xi\,e^{-ik\Tout \xi}D_h(\xi)\right|^2$, and the reflecting power is
\begin{equation}\label{eq:diffractionprofile1}
    \mathcal{R}(\Tout) = \lambda q\,|D(q\Tout,q)|^2 = \left| \int d\xi~e^{-i k \Tout \xi} D_h(\xi) \right|^2 .
\end{equation}
\citeasnoun{AuthierSimon1968} showed that the plane-wave amplitude is the Fourier transform of the field produced at the exit surface by a point source on the entrance surface [see also \citeasnoun{Kohn2000}], and \citeasnoun{Mocella2003} used this relation to obtain the angular response of a thermally deformed crystal.

\subsection{Flat crystals}\label{sec:flatprofiles}

\begin{figure}[ht]
\centering
\includegraphics[width=\figwidth]{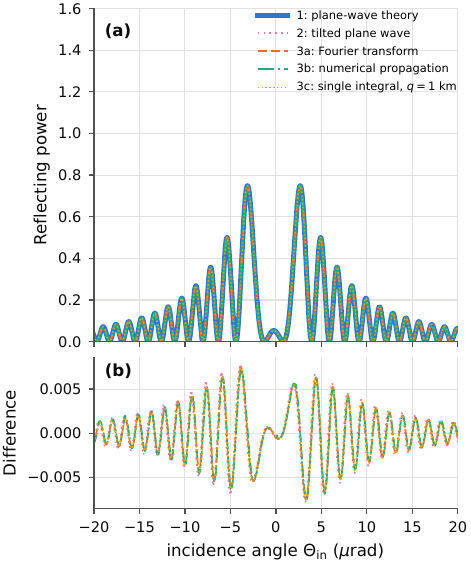}
\caption{Diffraction profile of a flat diamond~111 crystal, \SI{155}{\micro\meter} thick, with asymmetry angle $\alpha=5^\circ$ ($\gamma=0.969$), at \SI{17}{\kilo\eV} ($\theta_B=10.2^\circ$). (a) The five methods of Section~\ref{sec:flatprofiles}, all on an absolute scale, versus the incidence angle $\Tin$; the exit profiles of methods 3a--3c are plotted as $\gamma\mathcal{R}(\Tout)$ versus $\Tin=\Tout/\gamma$. (b) Difference between methods 2--3c and method 1. Susceptibilities: \chivals{(-5.0499+0.0015\,i)\times10^{-6}}{(3.2781-0.0039\,i)\times10^{-12}}. Calculated with the script \texttt{fig\_profiles\_flat.py} (see Data availability).}
\label{fig:diffractionprofile1}
\end{figure}

For a flat crystal $G$ depends on $x$ and $\tau$ only through $x-\tau/\gamma$, which gives $\Tout=\gamma\Tin$, a well-known result: the incident and exit angles are related by the asymmetry factor. As a consistency test, we calculated the diffraction profile of a flat asymmetric crystal ($\alpha=5^\circ$, $\gamma=0.969$) in five ways (Fig.~\ref{fig:diffractionprofile1}):
\begin{enumerate}[leftmargin=*, itemsep=1pt, topsep=2pt]
    \item the plane-wave dynamical theory, with the equations of \citeasnoun{guigaySanchezdelrio2024};
    \item the response to a tilted plane wave, equation~(\ref{eq:acceptanceFlat});
    \item the diffracted wave propagated to the far field:
    \begin{enumerate}[label=(\alph*), leftmargin=*, itemsep=1pt, topsep=1pt]
    \item the Fourier transform, equation~(\ref{eq:diffractionprofile1}), of the exit field of equation~(\ref{eq:prop_flat_asymmetric});
    \item the numerical propagation of that exit field to $q=\SI{1}{\kilo\meter}$ with the WOFRY integral propagator (direct summation of the Fresnel--Kirchhoff integral);
    \item the field at $q=\SI{1}{\kilo\meter}$ from the single-integral expression, equation~(\ref{eq:p0anaanyq}).
    \end{enumerate}
\end{enumerate}
In methods~3b and~3c the far-field intensity is multiplied by $\lambda q$, equation~(\ref{eq:diffractionprofile1}). Methods~3a--3c give the exit profile $\mathcal{R}(\Tout)$; the reflecting power versus the incidence angle is then $\mathcal{R}(\Tin)=\gamma\mathcal{R}(\gamma\Tin)$, which is compared with methods~1 and~2. As expected, the five curves coincide without any adjustment, including the Pendell\"osung fringes.

\begin{widefigure}
\centering
\includegraphics[width=0.9\textwidth]{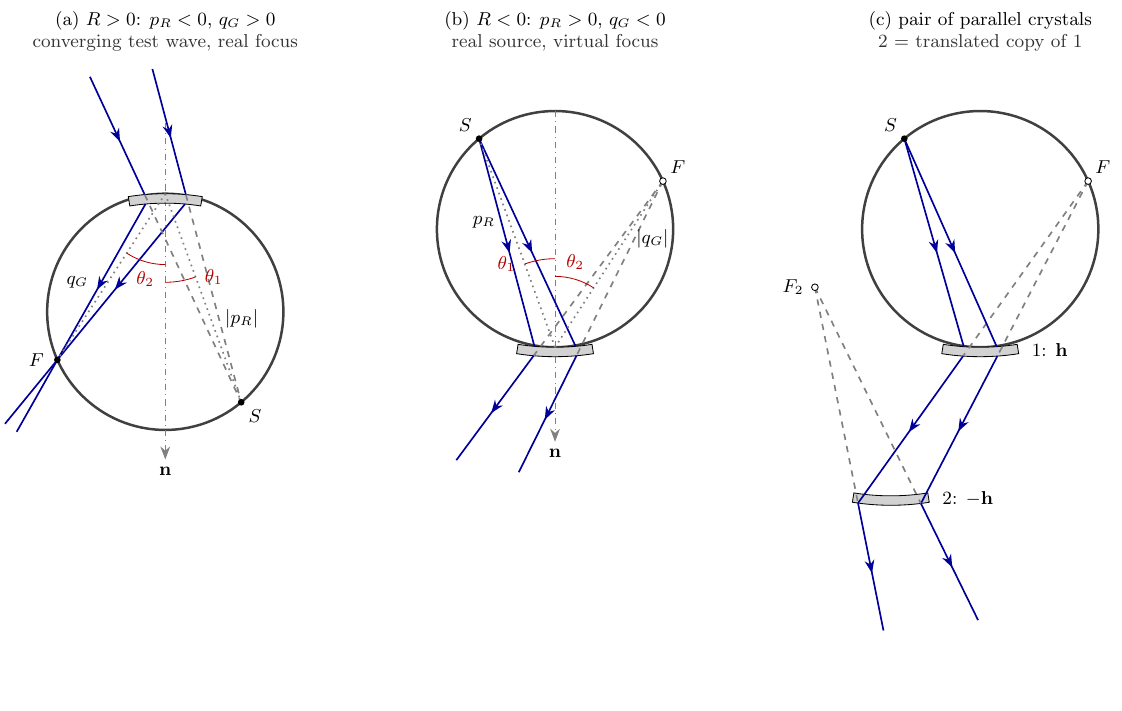}
\caption{Rowland condition for a bent Laue crystal (angles exaggerated; orientation as in Fig.~\ref{fig:sketch}). The crystal, of radius $|R|$, is tangent to the Rowland circle of diameter $|R|$; the source $S$ of the test wave and the geometric focus $F$ lie on the circle, at the distances $|p_R|=|R|\cos\theta_1$ and $|q_G|=|R|\cos\theta_2$ along the chords at the angles $\theta_1$ and $\theta_2$ to the normal $\mathbf{n}$. (a) $R>0$, source facing the convex side: the test wave converges to a point behind the entrance surface ($p_R<0$) and the focus is real ($q_G>0$). (b) $R<0$, source facing the concave side: real source ($p_R>0$) and virtual focus, upstream of the crystal ($q_G<0$). (c) Pair of parallel crystals (Section~\ref{sec:LLoptimization}): the second crystal, a translated copy of the first one, reflects with $-\mathbf{h}$; its source is the virtual focus $F$ of the first crystal and its own virtual focus $F_2$ is the image of $S$, so that the exit beam is parallel to the incident beam (the distance between the crystals is exaggerated; it is neglected in the calculation). Dashed: virtual rays.}
\label{fig:rowland}
\end{widefigure}

\subsection{Bent crystals}\label{sec:bentprofiles}

For a bent crystal the two profiles of Section~\ref{sec:twoprofiles} are no longer related by a change of scale. The acceptance $\mathcal{R}(\Tin)$ is measured with a test wave matched to the curvature of the diffracting planes, so that the whole crystal works at the same deviation $\Tin$; its shape is set by the strain gradient, which spreads the Bragg condition through the thickness. The exit profile $\mathcal{R}(\Tout)$, for a point source on the entrance surface, is set instead by the curvature of the reflected wavefront. The two profiles therefore have different widths and heights, but the same integral (Section~\ref{sec:integrated}).

\emph{Test wave for a bent crystal.} The diffracting planes rotate along the entrance surface together with the surface itself, by an angle $\tau/(R\cos\theta_1)$ at the point of the surface at a distance $\tau/\cos\theta_1$ from its centre. The angle between a plane wave and the planes therefore changes along the surface, and a plane wave is not the appropriate test wave. The rays of a point source at a distance $p$ rotate as well, by $\tau/p$ to first order. When the two rotations are equal the rays meet all the planes at the same angle, and the whole entrance surface works at the same deviation $\Tin$. In the expressions of Section~\ref{sec:theory} the rotation of the planes, with the elastic corrections, is carried by the terms $\mu_2$ and $g$ of the phase, and the condition is that the effective source distance $p_e$ of equation~(\ref{eq:anypandanyq}) becomes infinite. This gives the distance
\begin{equation}\label{eq:pR}
    p_R = \frac{\gamma^2 R}{\gamma^2\mu_2+g} = -R\cos(\alpha+\theta_B) .
\end{equation}
The second form follows from $\gamma^2\mu_2+g=-\gamma^2/\cos\theta_1$ (Section~\ref{sec:cylindrical}), valid for any asymmetry and any elastic factor, isotropic or anisotropic: $p_R$ does not depend on $\rho_\nu$.
This is the geometrical ``Rowland condition'' (Fig.~\ref{fig:rowland}): the source lies on the circle of diameter $|R|$ tangent to the crystal surface at its centre, at the distance $|p_R|$ along the chord at the angle $\theta_1$ to the normal. Note that $R$ and $p_R$ have opposite signs. The test wave is the wave of a source at the distance $p_R$, $D_\text{inc}(\tau)=\exp(ik\tau^2/2p_R)$. With it the exit intensity does not depend on $x$ (numerically, to $10^{-14}$ in the examples below), and equation~(\ref{eq:acceptanceFlat}) becomes
\begin{equation}\label{eq:acceptance}
	\mathcal{R}(\Tin) = \frac{1}{\gamma} \left| \int_{\gamma (x-a)}^{\gamma (x+a)} e^{ik(\tau^2/2p_R+\Tin\tau)}\, G(x, \tau)\, d\tau \right|^2 ,
\end{equation}
which is evaluated with the arbitrary-wavefront calculation of the code.

\begin{figure}[ht]
\centering
\includegraphics[width=\figwidth]{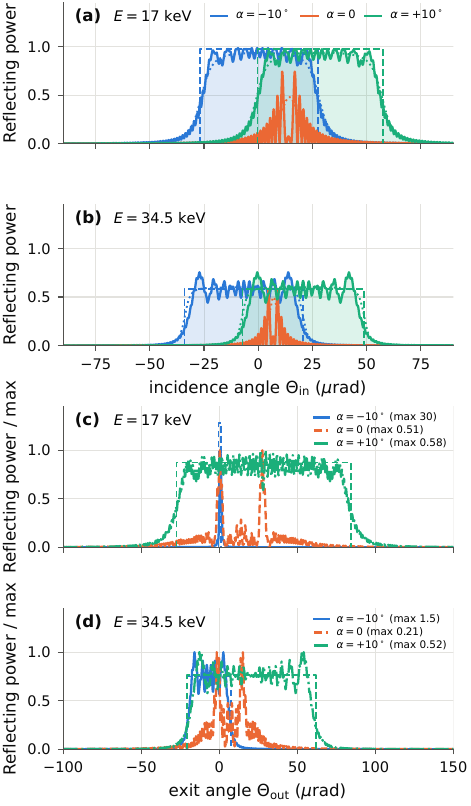}
\caption{Diamond~111, \SI{155}{\micro\meter} thick, bent to $R=\SI{-1}{\meter}$ ($\rho_\nu=0.05$), with $\alpha=-10^\circ$, $0$ and $+10^\circ$, at \SI{17}{\kilo\eV} ($\theta_B=10.2^\circ$; a, c) and \SI{34.5}{\kilo\eV} ($\theta_B=5.0^\circ$; b, d). (a, b) Acceptance $\mathcal{R}(\Tin)$, equation~(\ref{eq:acceptance}), with the matched wave of a real source on the Rowland circle, $p_R=\cos\theta_1$~m (solid lines), and the Penning--Polder model (dotted lines). (c, d) Exit profile $\mathcal{R}(\Tout)$, equation~(\ref{eq:diffractionprofile1}), divided by its maximum (given in the legend). The Penning--Polder curves, whose angles are measured from the Bragg condition at the entrance surface, are shifted to the centroids of our curves (shift up to \SI{28}{\micro\radian}); the shift changes neither the width, the height nor the integral. Thin dashed rectangles: box approximation of the asymmetric crystals (Section~\ref{sec:bentprofiles}), with the heights of (c, d) divided by the same maxima. Susceptibilities at \SI{17}{\kilo\eV} as in Fig.~\ref{fig:diffractionprofile1}; at \SI{34.5}{\kilo\eV}: \chivals{(-1.2253+0.0001\,i)\times10^{-6}}{(1.9273-0.0004\,i)\times10^{-13}}.}
\label{fig:rcCurved}
\end{figure}

Fig.~\ref{fig:rcCurved} shows the two profiles for the same diamond crystal bent to $R=\SI{-1}{\meter}$, i.e.\ with the source facing the concave side as in Section~\ref{sec:LLoptimization}, with the isotropic elastic factor $\rho_\nu=0.05$ (Section~\ref{sec:cylindrical}), for three asymmetry angles and two photon energies. 
The acceptance profiles (a,b) are computed with the matched wave of equation~(\ref{eq:pR}).
The asymmetric crystals show a band with nearly flat top.
For the symmetric crystal the acceptance profile is the narrow fringed curve of the flat symmetric crystal, close to that of Fig.~\ref{fig:diffractionprofile1}, whatever the radius. The figure also shows the profiles given by the Penning--Polder model \cite{PenningPolder1961}, as implemented in the code of \citeasnoun{codeCRYSTAL}, a model commonly used for bent crystals with a significant strain gradient.
It gives bands of nearly the same width.
The Penning--Polder model does not reproduce the fringes, and it is not meant for the symmetric crystal (no strain gradient).

The exit profiles are very different from the acceptance. 
The two signs of $\alpha$, which have almost the same acceptance, are not equivalent for the reflected beam: for $\alpha=-10^\circ$ at \SI{17}{\kilo\eV} the factor $\mu_1$ almost vanishes and the beam of a source on the entrance surface leaves the crystal nearly collimated: its width, \SI{1.3}{\micro\radian}, is close to the diffraction limit $\lambda/2a=\SI{1.35}{\micro\radian}$ of the aperture $2a=\SI{54}{\micro\meter}$.

\emph{Box approximation.} The two profiles of an asymmetric bent crystal are close to boxes (rectangles), whose centre, widths and heights follow from the constants of Table~\ref{tab:symbols} (dashed in Fig.~\ref{fig:rcCurved}):
\begin{enumerate}[label=(\roman*), leftmargin=*, itemsep=1pt, topsep=2pt]
\item \emph{Acceptance.} It is centred at $\Theta_c=-t_1\sin\theta_1/(2R)$, the rotation of the diffracting planes over the lateral displacement $(t_1/2)\sin\theta_1$ of the incident beam at mid-thickness; in the examples of Fig.~\ref{fig:rcCurved} this agrees within \SI{0.5}{\micro\radian} with the centroids of the computed curves, and it also gives the centre of the acceptance of the symmetric crystal. With the matched wave the rotation of the planes is compensated, and what remains is the strain gradient $A$: the Bragg condition changes along the path of the beam through the thickness, and the crystal reflects a band of angles of width
\begin{equation}\label{eq:boxWin}
W_\text{in}=\frac{2a|g|}{\gamma |R|}=\frac{|A|\,t_1}{k\sin2\theta_B},
\end{equation}
smoothed at its edges over about the width of the flat crystal. The height of the band is set by the ratio $\Omega/A$ of the Kummer function,
\begin{equation}\label{eq:boxHin}
H_\text{in}\simeq 1-\exp(-2\pi\Omega/|A|),
\end{equation}
with small oscillations and an overshoot at the edges of the band. This is the static scattering factor $1-\exp(-\pi/2|B|)$ of \citeasnoun{Chukhovski1977} [their equations~(3.1) and~(5.1)], with their parameter $|B|=|A|/4\Omega$. In Fig.~\ref{fig:rcCurved}, $W_\text{in}=54$--\SI{58}{\micro\radian}, and $H_\text{in}=0.97$ at \SI{17}{\kilo\eV} and 0.58 at \SI{34.5}{\kilo\eV}; the area $W_\text{in}H_\text{in}$ agrees within 3\% with the integrated reflectivity of the computed curves. For $\Omega\ll|A|$ it tends to $2\pi\Omega\,t_1/(k\sin2\theta_B)$, independent of the bending.
\item \emph{Exit profile.} It is centred at the same angle $\Theta_c$ (within \SI{0.5}{\micro\radian} in Fig.~\ref{fig:rcCurved}). Its width is the divergence given to the Borrmann fan by the curvature phase $-k\mu_1x^2/2R$ of equation~(\ref{eq:propagator_bent}), or, when $\mu_1$ almost vanishes, the diffraction limit of the aperture $2a$ of the fan, whichever is larger:
\begin{equation}\label{eq:boxWout}
W_\text{out}=\max\left(\frac{2a|\mu_1|}{|R|},\frac{\lambda}{2a}\right).
\end{equation}
Its height follows from the equality of the integrals (Section~\ref{sec:integrated}), $H_\text{out}=W_\text{in}H_\text{in}/W_\text{out}$, and can exceed 1 when the exit profile is narrower than the acceptance.
\end{enumerate}
For a symmetric crystal ($A=0$) $W_\text{in}$ vanishes and the acceptance is that of the flat crystal, whatever the radius; the box approximation does not apply.

\subsection{Integrated reflectivity}\label{sec:integrated}

For the design of a monochromator the first quantity of interest is the integrated reflectivity, which measures the flux accepted from a divergent or polychromatic beam. It is the same for the two scans, $\int\mathcal{R}(\Tin)\,d\Tin=\int\mathcal{R}(\Tout)\,d\Tout$. For a flat crystal this follows from $\Tout=\gamma\Tin$ and the factor $1/\gamma$ of equation~(\ref{eq:acceptanceFlat}). For a bent crystal the phase of $G$ depends on $x$ and $\tau$ separately, but its modulus depends only on the position in the Borrmann fan, $x-\tau/\gamma$ (Section~\ref{sec:theory}). By Parseval's theorem, $\int|\tilde f(\Theta)|^2d\Theta=\lambda\int|f(x)|^2dx$ with $\tilde f(\Theta)=\int f(x)\,e^{-ik\Theta x}dx$, both integrals then equal $\lambda\int|G|^2du$ over the fan, with $u=x-\tau/\gamma$: the power reflected from one entry point to all exit points (exit profile) equals the power reaching one exit point from all entry points (acceptance), although the two profiles have different widths.

\begin{figure}[ht]
\centering
\includegraphics[width=\figwidth]{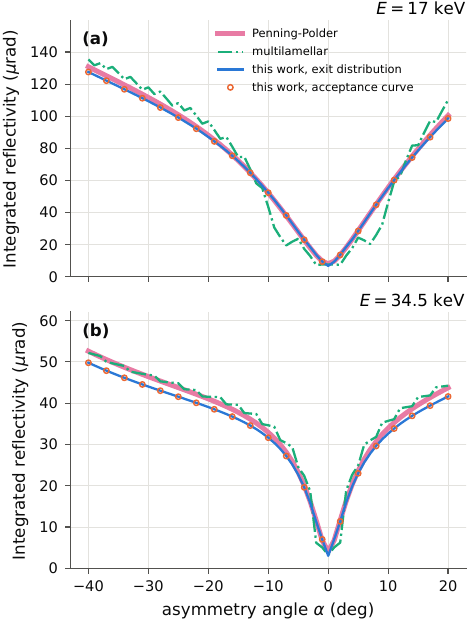}
\caption{Integrated reflectivity of a diamond~111 crystal, \SI{155}{\micro\meter} thick, bent to $R=\SI{-1}{\meter}$ ($\rho_\nu=0.05$), as a function of the asymmetry angle, at (a) \SI{17}{\kilo\eV} and (b) \SI{34.5}{\kilo\eV}. Thick line: Penning--Polder model; dash-dotted line: multilamellar model, both from the code of \citeasnoun{codeCRYSTAL}. Thin line: this work, integral of the exit profile [equation~(\ref{eq:diffractionprofile1})]. Circles: this work, integral of the acceptance [equation~(\ref{eq:acceptance})]. All the values are on an absolute scale.}
\label{fig:rcCurvedAlpha}
\end{figure}

Fig.~\ref{fig:rcCurvedAlpha} shows the integrated reflectivity as a function of the asymmetry angle for the bent diamond crystal of Section~\ref{sec:bentprofiles}. The integrals of the exit profile and of the acceptance, computed independently, agree within 0.5\% over the whole scan. The integrated reflectivity is minimum for the symmetric crystal, where it has the value of the flat crystal for any radius, and it grows rapidly with $|\alpha|$: by a factor of 19 at $\alpha=-40^\circ$ and \SI{17}{\kilo\eV}.

The figure also shows the integrated reflectivities given by the Penning--Polder and by the multilamellar models \cite{codeCRYSTAL}, computed with the same elastic factor $\rho_\nu=0.05$ (in that code, an isotropic plate with Poisson ratio 0.05 bent in plane stress, for which $\rho_\nu=\nu$). The comparison involves no adjustable parameter. For $|\alpha|\ge10^\circ$ the Penning--Polder values are close to ours, slightly higher at \SI{34.5}{\kilo\eV}. The differences are larger near $\alpha=0$, where the strain gradient vanishes and the Penning--Polder model is not expected to hold. The multilamellar model follows the same trend with larger deviations, especially at small $|\alpha|$. The real, anisotropic, diamond plate has an effective elastic factor $\rho_\text{eff}$ that depends on $\alpha$ and is much larger (Section~\ref{sec:anisotropy}); this does not change the comparison of the models.

\section{Specifying crystals for a bent double-Laue monochromator}
\label{sec:LLoptimization}

When designing an X-ray monochromator, a double Laue reflection is preferred at high energies (above \SIrange{30}{50}{\kilo\eV}; Section~\ref{sec:Intro}). The design must adapt to the requirements in terms of flux, spectral range and resolution, and focal dimensions.
For that, the crystal parameters (material, reflection, thickness, cut, asymmetry) must be combined with constraints from the beamline layout (position of the monochromator, distance between the crystals) and from the input beam (power load, prefocused or not).
We discuss here some points related to the projected Laue--Laue monochromator for the ESRF ID11 beamline. We show how the calculations presented in this paper may help to optimize the crystal parameters. ID11 has undulator sources (up to three undulators in series). The small size and divergence of the source make sagittal focusing unnecessary, therefore bending the crystals in one direction (diffraction plane) is enough to increase the integrated reflectivity and hence the flux; with the crystals on the Rowland condition (below) the pair does not focus, the exit beam appearing to come from the source.

\emph{Crystal bending radius.} The crystals are mounted in a bender, therefore it is possible to adapt the radius. However, a bent crystal in general correlates photon energy and position in the diffracted beam, which is usually not wanted.
The correlation is removed by bending the crystal to the Rowland condition: for a source at a distance $p$, $R=-p/\cos(\alpha+\theta_B)$ [equation~(\ref{eq:pR})]. For a real source ($p>0$), the crystal is bent with its concave side facing the source ($R<0$) [Fig.~\ref{fig:rowland}(b)]. 
With $R$ fixed in this way (it depends on the reflection, the photon energy and the asymmetry angle), the thickness and asymmetry angle are the parameters left to reconcile flux and resolution ($\Delta E/E\approx\Delta\Tin/\tan\theta_B$, with $\Delta\Tin$ the width of the acceptance diffraction profile).

\begin{figure}[ht]
\centering
\includegraphics[width=\figwidth]{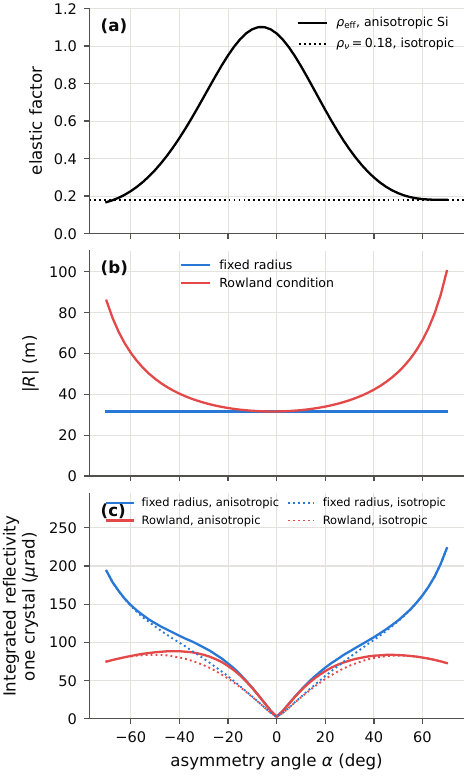}
\caption{Bent Si~111 crystal (ID31 cut), \SI{2.5}{\milli\meter} thick, at \SI{70}{\kilo\eV}, versus the asymmetry angle (Section~\ref{sec:LLoptimization}), for a fixed radius (blue) and the Rowland radius (red). (a) Elastic factor. (b) Radius of curvature. (c) Integrated reflectivity. Solid lines: anisotropic plate; dotted lines: isotropic plate. Susceptibilities: \chivals{(-1.9669+0.0005\,i)\times10^{-7}}{(0.1095-0.0001\,i)\times10^{-13}}.}
\label{fig:id11}
\end{figure}

\begin{figure}[ht]
\centering
\includegraphics[width=\figwidth]{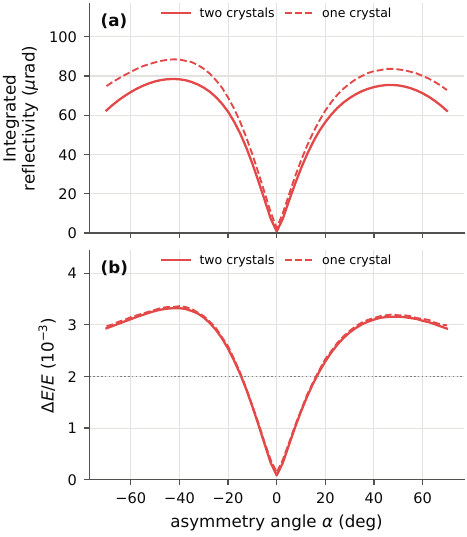}
\caption{Pair of bent Si~111 crystals as in Fig.~\ref{fig:id11} (anisotropic plate), the first one bent to the Rowland radius and the second one parallel to the first ($-\alpha$, radius $R$) (solid lines), compared with one crystal bent to the Rowland radius (dashed lines). (a) Integrated reflectivity, equation~(\ref{eq:pair}) for the pair. (b) Relative energy bandwidth, $\Delta E/E=\Delta\Tin/\tan\theta_B$ with $\Delta\Tin$ the FWHM of the reflecting power; dotted: ID11 target.}
\label{fig:id11pair}
\end{figure}

\emph{The crystal.} The crystal is defined by its cut, i.e.\ (i) the diffraction plane and (ii) the asymmetry angle, and by (iii) its thickness.
\begin{enumerate}[label=(\roman*), leftmargin=*, itemsep=1pt, topsep=2pt]
\item \emph{The diffraction plane} is defined by the reflection, here 111, and by the direction $v_\perp$ perpendicular to the diffraction plane, which must be perpendicular to $\mathbf{h}$. A suitable choice of the diffraction plane avoids the twist of the bent crystal. Following the ID31 monochromator (ESRF ID31 Technical Design Report, internal document; V.~Honkim\"{a}ki, personal communication) we selected $v_\perp=[\bar{1}10]$. The diffraction plane is then a mirror symmetry plane of the cubic lattice, and a plate bent by a single moment does not twist, for any asymmetry. For the 111 reflection this is the only such cut (\SIsec{5.4}, Table~S10 and Fig.~S8). The effective elastic factor of the plate, free to bend anticlastically (plane stress), is given by equation~(\ref{eq:rhoeff}) [Fig.~\ref{fig:id11}(a), with the isotropic value $\rho_\nu=0.18$, i.e.\ $-s_{13}/s_{11}$ of the symmetric cut]. It is much larger than the isotropic value for small asymmetries, tends to 1.07 for $\alpha\to0$ (Section~\ref{sec:anisotropy}), and is not even in $\alpha$, so that the sign of $\alpha$ is part of the design. The 113 reflection is also in the diffraction plane ($[113]$ is perpendicular to $[\bar{1}10]$, at $29.5^\circ$ from $[111]$): for $\alpha=12.5^\circ$ and $-12.5^\circ$ of the 111 reflection it works with an asymmetry of $42.0^\circ$ and $17.0^\circ$, respectively, and it can be used for experiments requiring a higher resolution.

\item \emph{The asymmetry angle $\alpha$.} The surface normal is obtained by rotating $[\bar{1}\bar{1}2]=[111]\times[\bar{1}10]$ (the normal of the symmetric cut) about $[\bar{1}10]$ by $\alpha$. With the diffraction plane and the thickness fixed, $\alpha$ is chosen to combine a high flux and the required energy resolution, two requirements that run in opposite directions. Fig.~\ref{fig:id11} shows an example for ID11: a Si~111 crystal \SI{2.5}{\milli\meter} thick at \SI{70}{\kilo\eV}, with the source at $p=\SI{31.6}{\meter}$, bent either to a fixed radius (the Rowland radius of the symmetric crystal) or to the Rowland radius of each $\alpha$ [Fig.~\ref{fig:id11}(b)]. With the fixed radius the integrated reflectivity grows steadily with $|\alpha|$, but the source leaves the Rowland circle and the energy--position correlation reappears. With the Rowland radius, absorption along the longer paths lowers the reflecting power, so that the integrated reflectivity [Fig.~\ref{fig:id11}(c)] has a maximum near $|\alpha|=45^\circ$. The anisotropic plate gives a larger integrated reflectivity, mostly for small $|\alpha|$. A target resolution defines the useful asymmetry, which may not correspond to the maximum of flux: for ID11 the target is $\Delta E/E$ better than $2\times10^{-3}$, i.e.\ an acceptance narrower than $\Delta\Tin=\SI{57}{\micro\radian}$ at \SI{70}{\kilo\eV}. The asymmetry $|\alpha|=12.5^\circ$, with an acceptance of 47--\SI{50}{\micro\radian} ($\Delta E/E\approx1.7\times10^{-3}$, Fig.~\ref{fig:id11pair}) and about half of the maximum integrated reflectivity, is a good compromise.

\item \emph{The thickness} and the radius define the width of the acceptance, which scales as $t/|R|$ [equation~(\ref{eq:boxWin})]. The ID11 monochromator is placed closer to the source than in other ESRF beamlines, so that a smaller $|R|$ and thinner crystals give a similar resolution. The thickness used here, $t=\SI{2.5}{\milli\meter}$, results from a separate optimization.
\end{enumerate}

In the optimization process several iterations are required to optimize the asymmetry and the thickness together. The study of a single crystal is usually enough to define its parameters, since the second crystal is similar; however, some effects appear only in the combination of the two crystals, which is analysed below.

\emph{Two crystals.} We consider, as in the ID31 monochromator, two identical crystals mounted parallel to each other, the second one being translated along the beam to set the offset [Fig.~\ref{fig:rowland}(c)]. The second crystal reflects with $-\mathbf{h}$ on Bragg planes parallel to those of the first one, so that the exit beam is parallel to the incident beam. It works with the asymmetry $-\alpha$ and, with the same radius $R$, it is on the Rowland condition (neglecting the distance between the crystals), its source being the virtual focus of the first crystal [$q_G=R\cos\theta_2$, equation~(\ref{eq:qgeom})]; the geometry of the two crystals is detailed in Table~S11 of the supporting information. The integrated reflectivity of the pair is obtained from the acceptances $\mathcal{R}_{1,2}$ of the two crystals, each one computed for its own matched wave (Section~\ref{sec:bentprofiles}),
\begin{equation}\label{eq:pair}
	\mathcal{I}_2 = \max_\delta \int \mathcal{R}_1(\Tin)\,\mathcal{R}_2(\gamma_1\Tin+\delta)\,d\Tin  ,
\end{equation}
where $\delta$ is the detuning of the second crystal and the asymmetry ratio $\gamma_1$ of the first crystal maps a deviation $\Tin$ at the first crystal onto the second one. Equation~(\ref{eq:pair}) agrees within 0.2\% with a direct propagation of the wave through the two crystals with WOFRY elements (\SIsec{5.6}; OASYS workspace \texttt{ID11\_LaueLaue\_monochromator.ows} in the data repository).
Fig.~\ref{fig:id11pair} compares the pair with one crystal. At this energy the absorption is weak and the reflecting power at the top of the band is close to 1, so that the pair keeps about 90\% of the integrated reflectivity of one crystal for $|\alpha|\ge10^\circ$, and its bandwidth is slightly smaller than that of one crystal, the acceptance of the second crystal being matched to the first one. The pair thus keeps nearly the bandwidth and most of the flux selected with the first crystal. The heat load and the resulting thermal deformation of the first crystal are not included here; they can be treated with the same approach, as done for the diffraction profile of a thermally deformed crystal by \citeasnoun{Mocella2003}.

\section{Conclusions}
\label{sec:summary}

Flat and cylindrically bent Laue crystals can now be used as standard elements of wave-optics beamline simulations. The model rests on the closed-form propagator of the Takagi--Taupin equations for a constant strain gradient \cite{GuigayFerrero2013, GuigayFerrero2016}: one integral transforms the wavefront at the entrance of the crystal into the wavefront at its exit, in symmetric or asymmetric geometry, for elastically isotropic or anisotropic plates (through an effective elastic factor), and for a point source the field at any distance behind the crystal is also a single integral. The implementation, in the WOFRY package of OASYS, evaluates the costly special function once per crystal configuration, so that focal scans and intensity maps are obtained in seconds.

The code reproduces the intensity maps of the propagated beam computed independently by \citeasnoun{Nesterets2008}, the focal positions and widths published for symmetric and asymmetric bent crystals, except two widths that we believe to be in error (Section~\ref{sec:benchmarking}), and the virtual foci of \citeasnoun{Wang2026} and \citeasnoun{Wang2024}. The supporting information adds a strongly asymmetric flat crystal \cite{Kohn2000} and the internal wavefield of \citeasnoun{Nesterets2008}.
The validation showed that the susceptibilities $\chi_0$, $\chi_h$ and $\chb$ must all be expressed in the time convention of the propagator: a mixed set reverses the anomalous absorption. It changes the focal intensities and, at low energy where $\Imag(\chi_h\chb)$ is relatively large, also the position and even the existence of the foci. The intensities published in \citeasnoun{GuigayFerrero2013} and at \SI{20}{\kilo\eV} in \citeasnoun{GuigayFerrero2016} are corrected in the supporting information.

The same propagator gives the diffraction profiles of bent crystals on an absolute scale, well approximated by boxes of closed-form width and height: the acceptance profile, as the response to an incident wave matched to the curvature of the diffracting planes (a source on the Rowland circle), and the exit profile, the angular distribution of the reflected beam in the far field. From them follow the bandwidth and the integrated reflectivity as functions of thickness, curvature and asymmetry, the quantities needed to design a monochromator. For the bent diamond crystal studied, the integrated reflectivities agree closely with the Penning--Polder model, with the same elastic factor and no adjustable parameter, for $|\alpha|\ge10^\circ$, while the multilamellar model deviates more; both deviate further near $\alpha=0$, where the strain gradient vanishes. These results can be used to specify the crystals of a bent Laue monochromator, as shown for the projected ESRF ID11 monochromator: a twist-free cut, the crystals bent to the Rowland condition, and an asymmetry angle chosen for the target resolution rather than for the maximum flux, using the elastic factor of the actual cut. For two parallel crystals, the integrated reflectivity follows from the acceptances of the two crystals, in agreement with a direct propagation through both.

The present model is one-dimensional and monochromatic. It can already be used in OASYS\slash WOFRY to calculate dynamical focusing, also for partially coherent beams through their coherent modes, and to compute crystals in sequence, as in a double-crystal monochromator, or combined with other beamline components (e.g.\ slits, lenses).

A natural next step is the polychromatic case, combining the dynamical focusing described here with ray tracing and with the polychromatic (single-ray) focusing of bent Laue crystals \cite{Schulze1998, PengQi, PengQi2021, guigaySanchezdelrio2022}.

\DataAvailability{The calculation engine and the optical element are part of \texttt{wofryimpl} (\url{https://github.com/oasys-kit/wofryimpl}); the widget is distributed with the WOFRY add-on of OASYS. The supporting information, the Python scripts that produce all the figures and numerical values of this paper and of the supporting information, and the corresponding OASYS workspaces are available at \url{https://doi.org/10.5281/zenodo.24779220}.}

\begin{acknowledgements}
We are grateful to Jonathan Wright for ideas and discussions on monochromator optimization, and to Veijo Honkim\"{a}ki for information on the ID31 monochromator.
\end{acknowledgements}
\begin{funding}
This work was funded by the European Synchrotron Radiation Facility (ESRF).
\end{funding}

\ConflictsOfInterest{None.}

\bibliography{iucr} 

\end{document}